\documentclass[11pt]{amsart}
\usepackage{geometry}                
\usepackage{ucs} 
\usepackage{xcolor}

\usepackage{float} 

\usepackage{graphicx}
\usepackage{amsmath,amssymb}
\usepackage{bbm}
\usepackage{mathtools}
\usepackage{hyperref}
\hypersetup{
	colorlinks,
	linkcolor={red!70!black},
	citecolor={blue!60!black},
	urlcolor={blue!80!black}
}

\theoremstyle{plain}
\newtheorem{theorem}{Theorem}
\newtheorem*{theoremstar}{Theorem}
\newtheorem{corollary}[theorem]{Corollary}
\newtheorem{proposition}[theorem]{Proposition}	
\newtheorem*{propositionstar}{Proposition}
\newtheorem{lemma}[theorem]{Lemma}
\newtheorem*{lemmastar}{Lemma}
\newtheorem{assumption}{Assumption}
\newtheorem{definition}{Definition}

\theoremstyle{remark}

\newtheorem{remark}[theorem]{Remark}

\newcommand{\mB}{\mathbf{B}}
\newcommand{\mT}{\mathbf{T}}
\newcommand{\mL}{\mathbf{L}}
\newcommand{\mF}{\mathbf{F}}
\newcommand{\mbF}{\mathbb{F}}
\newcommand{\mR}{\mathbf{R}}
\newcommand{\mS}{\mathbf{S}}
\newcommand{\wrt}{\textit{w.r.t.\,}}
\newcommand{\ie}{\textit{i.e.} }

\newcommand{\h}{\alpha}
\newcommand{\params}{\boldsymbol{\theta}}
\newcommand{\barv}{\bar{v}}

\usepackage[disable]{todonotes}

\newcommand{\rem}[1]{\todo[inline, color=gray!60!white]{\small \texttt{Remarque}: #1}}

\newcommand{\defe}{:=}
\newcommand{\norm}[1]{\|#1\|}

\title[Behaviours of large assemblies of neurons]{Bifurcation theory can predict behaviours of large assemblies of neurons}

\author[Faugeras]{Olivier Faugeras$^*$}
\author[Veltz]{Romain Veltz$^\dagger$}
\thanks{$^*$Cronos Team, Centre Inria d'Universit\'e C\^ote d'Azur, France. Email: \texttt{olivier.faugeras@inria.fr}}
\thanks{$^\dagger$Cronos Team,Centre Inria d'Universit\'e C\^ote d'Azur, France. Email: \texttt{romain.veltz@inria.fr}}

\date{}   

\begin{document}
\begin{abstract}
Large neuronal networks are notoriously difficult to analyse mathematically. A natural approach is to study their mean-field limit and investigate whether it captures the behaviour of finite-size populations. We address this question for networks of FitzHugh--Nagumo neurons driven by Brownian noise and coupled through electrical synapses.

We establish the well-posedness of the associated nonlinear Fokker--Planck equation and study its bifurcation structure. In particular, we prove the existence of stationary density solutions for arbitrary coupling strengths and investigate how these equilibria change as model parameters vary. 
We prove a principle of linearised stability for the equilibria.
Using centre-manifold reduction and infinite-dimensional bifurcation theory, we obtain a rigorous framework for the analysis of local bifurcations.
The resulting bifurcation diagrams exhibit a rich dynamical structure, including codimension-one and codimension-two bifurcations, periodic orbits, and secondary bifurcations. 

Finally, we demonstrate that the bifurcation structure of the mean-field equations provides an accurate description of the collective dynamics observed in finite-size networks.
\end{abstract}
\maketitle
\section{Introduction}

The ability to predict the behaviour of large assemblies of interconnected neurons is one of the central goals of mathematical neuroscience. Without the capacity to produce experimentally testable predictions, mathematical neuroscience remains primarily a theoretical enterprise.

Consider, for example, a cortical column in the human brain. Such a column contains more than $10^4$ densely interconnected neurons distributed across six layers \cite{kandel_principles_2013}. Mathematical models of these neuronal networks typically involve tens of thousands of stochastic differential equations (SDEs), depending on many parameters. In practice, it is extremely difficult to predict how the solutions change as these parameters vary or, equivalently, to determine parameter regimes that produce a desired behaviour, such as oscillations at a prescribed frequency.
We refer to this large system of equations as the microscopic model (MiMo).

It turns out that several mathematical techniques can provide partial answers to these questions.

A first class of methods aims at reducing the dimensionality of the MiMo. Roughly speaking, if the MiMo satisfies suitable general assumptions, two remarkable phenomena emerge as the number of neurons $N$ tends to infinity. 

The first, known as propagation of chaos \cite{sznitman_topics_1991,graham_asymptotic_1996}, states that if the initial conditions are independent random variables, then any finite collection of neurons becomes asymptotically independent, despite the coupling between neurons. 

The second phenomenon, known as concentration of measure \cite{ledoux_concentration_2005}, implies that the probability laws associated with any finite subset of neurons converge towards a common law as $N$ tends to infinity. This limiting law is referred to as the mean-field limit.

The mean-field limit can be represented in at least two complementary ways: first, by a system of stochastic differential equations of McKean--Vlasov type, and second, by a nonlocal partial differential equation, also known as a nonlinear Fokker--Planck equation. We refer to this much smaller system as the mesoscopic model (MeMo).

These ideas have already been employed in a rapidly growing body of work in mathematical neuroscience. We mention the work of Baladron et al. and Bossy et al. \cite{baladron_mean-field_2012,bossy_clarification_2015} on networks of Hodgkin--Huxley and FitzHugh--Nagumo neurons, Lu\c{c}on and Stannat \cite{lucon_mean_2013} on spatially distributed networks, and Lu\c{c}on and Poquet \cite{lucon_emergence_2020,lucon_periodicity_2021,lucon_existence_2024} on the emergence of oscillatory behaviours and periodic solutions.

An important related question concerns the long-time behaviour of the MeMo, and in particular the existence and nonlinear stability of stationary solutions. For the kinetic FitzHugh--Nagumo model, Mischler, Qui\~ninao and Touboul proved well-posedness and exponential nonlinear stability in a weak-connectivity regime \cite{mischler_kinetic_2016}. For spiking-neuron models, Cormier, Tanr\'e and Veltz studied convergence towards invariant probability measures, and subsequent work established nonlinear stability criteria \cite{cormier_long_2020,cormier_if_stability_2024,cormier_stability_2025}. Exponential relaxation through Wasserstein contraction was obtained for the stochastic Morris--Lecar model \cite{herda_morris_lecar_2025}. Perthame, Rieutord and Salort proved convergence to a steady state for inhibitory age-structured networks without delay, while sufficiently large delays can lead to periodic solutions \cite{perthame_rieutord_salort_2025}. Nonlinear asymptotic stability has also been studied for stochastic neural fields and Fokker--Planck equations with partial diffusion \cite{carrillo_roux_solem_stability_2025,ambrogi_he_salort_2026}. These works use, among others, semigroup methods, Doeblin--Harris estimates, entropy techniques and Wasserstein contraction.

This naturally leads to a second set of techniques for understanding how the solutions of the MeMo equations depend on the parameters of the model: bifurcation theory \cite{haragus_local_2010}. For nonlinear leaky integrate-and-fire models (NNLIF), C\'aceres, Carrillo and Perthame \cite{caceres_carrillo_perthame_2011} analysed stationary states and blow-up. Carrillo, Holden and Solem \cite{carrillo_holden_solem_2022} studied noise-driven transitions from homogeneous activity to spatial patterns, while Carrillo, Roux and Solem \cite{carrillo_roux_solem_bifurcation_2023} established a local analysis of stationary bifurcations for a nonlinear nonlocal Fokker--Planck equation. 

Time-periodic collective activity provides a complementary mechanism. Cormier, Tanr\'e and Veltz proved the existence of a Hopf bifurcation in a mean-field model of spiking neurons \cite{cormier_hopf_2021}, and Lu\c{c}on and Poquet studied oscillatory behaviour in the kinetic mean-field FitzHugh--Nagumo model \cite{lucon_periodicity_2021}. Synaptic delays can also produce persistent oscillations, as shown by periodic-solution results for delayed NNLIF and time-elapsed models \cite{ikeda_roux_salort_smets_2022,perthame_rieutord_salort_2025}; note that these results are not Hopf theorems for the full NNLIF PDE.

While a comprehensive bifurcation theory for stochastic differential equations is still lacking, the subject is well established for ordinary and partial differential equations \cite{haragus_local_2010}. We therefore propose to investigate the stability and bifurcations of the solutions to the MeMo nonlinear Fokker--Planck equation and to use the resulting insights to predict qualitative changes in the behaviour of the MiMo system, such as the emergence or disappearance of oscillatory activity within the neuronal population. This approach is justified by the fact that, when $N$ is sufficiently large, the MiMo dynamics are accurately approximated by those of the MeMo, as discussed above.

The crux of our strategy is to study the semigroup generated by the elliptic Fokker--Planck operator $\mF$ associated with the FitzHugh--Nagumo model. Using \cite{metafune_lp-regularity_2005}, we show that the infinitesimal generator $\mF^*$ (formal adjoint) generates an analytic strongly continuous semigroup, and transfer this result to its $L^2(\mathbb R^2,M)$ adjoint, thereby recovering $\mF$ on regular test functions, with $M(x)=\exp(\alpha(x_1^4+x_2^2))$. A related framework for the hypoelliptic Fokker--Planck equation was developed in \cite{mischler_kinetic_2016}. We prove a nonlinear stability result in the present setting. The criterion of \cite{cormier_stability_2025} does not apply directly, since it assumes a globally Lipschitz drift, but could potentially be extended using a suitable Lyapunov function.

Although our analysis has focused on the FitzHugh--Nagumo model \cite{ermentrout_mathematical_2010,coombes_neurodynamics_2023}, it is expected that the more biologically realistic Hodgkin--Huxley model, which was also considered in \cite{baladron_mean-field_2012,bossy_clarification_2015}, enjoys the same key properties. Indeed, its globally Lipschitz drift would greatly simplify the analysis. As a consequence, a bifurcation analysis of this nonlinear Fokker--Planck equation, similar to that carried out for the FitzHugh--Nagumo model, should also be possible. The main obstacle is computational rather than theoretical, as the corresponding equation is four-dimensional and therefore significantly more demanding to analyse numerically. A more accessible alternative -- because the drift is globally Lipschitz --  is provided by the Morris--Lecar model, another simplification of the Hodgkin--Huxley equations, which appears to be a promising candidate for extending the numerical bifurcation analysis developed in this work.

Networks of spiking neurons, in which the driving noise is not purely Brownian but may contain Poissonian components, or in which the membrane potential is reset upon reaching a threshold value as in integrate-and-fire models, can also be studied using the same fundamental ideas developed in this work, namely mean-field limits, nonlinear stability and bifurcation analysis. This area of mathematical neuroscience, which deals with discontinuous dynamics, is currently less developed than the theory of continuous neuronal models. Nevertheless, significant progress has recently been made; see, for example, \cite{drogoul_exponential_2021,cormier_long_2020,cormier_stability_2025} for scalar models and \cite{veltz2025analysismeanfieldlimitinteracting, cormier2026largenetworksintegrateandfireneurons, ambrogi_nonlinear_2026} for models with two variables. A recent review \cite{carrillo_nonlinear_2025} surveys many aspects of the interplay between neural networks, mean-field limits and partial differential equations, and provides an extensive guide to the relevant literature.

The remainder of the paper is organised as follows. In section~\ref{section:notations}, we introduce the notations used throughout the manuscript. Section~\ref{section:MiMoMeMo} presents the microscopic and mesoscopic neuronal models and recalls the relationship between them established in \cite{baladron_mean-field_2012,bossy_clarification_2015}. In section~\ref{section:problem}, we formulate the questions addressed in this work, while section~\ref{section:results} contains a summary of our main theoretical and numerical results. Section~\ref{section:stationary} is devoted to the proof of our first theoretical result, namely the existence of stationary solutions to the mesoscopic McKean--Vlasov equations. In section~\ref{section:centermanifold}, we establish our second theoretical result, the existence of a local centre manifold. We extend this result in section~\ref{sect:gpls} by proving a generalised principle of linear stability, our third theoretical result. These results provide the foundations for the numerical investigation of local bifurcations of the mesoscopic equations carried out in section~\ref{section:numerics}, which constitutes our first numerical contribution. Finally, in section~\ref{section:predictions}, we use the bifurcation analysis developed at the mesoscopic level to predict the behaviour of the microscopic model, yielding our second numerical contribution.

\section{Notations}\label{section:notations}

If $x$ and $y$ are two vectors of $\mathbb R^n$, $n \geq 1$, $\langle x, y \rangle$ is the usual Euclidean inner product of $x$ and $y$, and $\| x \|=\sqrt{\langle x, x \rangle}$ is the corresponding Euclidean norm. We denote by $B_R$, $R > 0$, the open ball of points $x$ satisfying $\| x \| < R$.

Similarly when $x$ and $y$ are two vectors of a Hilbert space $\mathcal H$, $\langle x, y \rangle_{\mathcal H}$ is the inner product of $x$ and $y$, and $\| x \|_{\mathcal H}=\sqrt{\langle x, x \rangle_{\mathcal H}}$ is the corresponding Hilbert norm.

We will be working with the measurable space $(\mathbb R^2, \mathcal B(\mathbb R^2))$, where $\mathcal B(\mathbb R^2)$ is the sigma-algebra of Borel sets.
We denote by $x=(v, w)$ the coordinates in $\mathbb R^2$ (the variables in the FitzHugh--Nagumo model) and by $dv\,dw = dx$ the corresponding Lebesgue measure. 

We will also be working with the set $\mathcal P(\mathbb R^2)$ of probability measures on the set $(\mathbb R^2, \mathcal B(\mathbb R^2))$. The set of measures of mass 0 on $(\mathbb R^2, \mathcal B(\mathbb R^2))$ is denoted by $\ker\int_{\mathbb R^2}$. These measures are represented by Greek letters such as $\mu$, $\nu$. The mass of a measure $\mu$  on $(\mathbb R^2, \mathcal B(\mathbb R^2))$  is the integral $\int_{{\mathbb R^2}} d\mu$. It is equal to 1 if $\mu \in \mathcal P(\mathbb R^2)$ and to $0$ if $\mu \in \ker\int_{\mathbb R^2}$. Most of the measures we deal with have densities \textit{w.r.t.} the Lebesgue measure $dx$, which we denote by Latin letters such as $p$ and $q$. We use the same notation for their densities: for example, when we state that the density $q(x)$ is in $\ker\int_{\mathbb R^2}$, we mean that $\int_{\mathbb R^2} q(x)\,dx=0$.

For a stochastic process $(X_t)_{t \geq 0}$ solution of an SDE, we denote by $\mathbb{E}_{\nu_0}[X_t]$ the expected value of $X_t$ with initial law $\nu_0$.

If $\mathcal X$ and $\mathcal Y$ are two Banach spaces, we denote by $\mathcal L(\mathcal X, \mathcal Y)$ the Banach space of bounded linear operators from $\mathcal X$ into $\mathcal Y$, and by $\mathcal L(\mathcal X)$ the same space when $\mathcal X = \mathcal Y$.

We set $L^2(\mathbb{R}^2, e^{\pm \Phi(x)}\,dx)\defe L^2(e^{\pm \Phi})$ and $H^2(\mathbb{R}^2, e^{\pm \Phi(x)}\,dx)\defe H^2(e^{\pm \Phi})$, and let $\mS:L^2(e^\Phi)\to L^2(e^{-\Phi})$ denote the multiplication operator by $e^\Phi$. The potential $\Phi$ is defined in section~\ref{subsec:adjoints}, Equation~\eqref{eq:Phi}.

The domain of the Fokker--Planck operator is $D(\mF_\infty) = \mathbf{S}^{-1} H^2(e^{-\Phi})$.

We set $\mathcal X \defe L^2(e^{\Phi})$ and $\mathcal Z \defe D(\mathbf F_\infty) \cap \ker\int_{\mathbb R^2}$.
\section{The Microscopic and Mesoscopic Models (MiMo and MeMo)}\label{section:MiMoMeMo}
Our work builds in part on the results of \cite{baladron_mean-field_2012,bossy_clarification_2015}. In these two papers, the authors describe the mean-field limits of networks of all-to-all connected FitzHugh--Nagumo and Hodgkin--Huxley neurons. The connections between the neurons are based on models of electrical and chemical synapses. Here, we focus on the case of FitzHugh--Nagumo neurons with electrical synapses.

We first recall the SDE of an isolated FitzHugh--Nagumo type neuron:
\begin{align}\label{eq:FN}
\left\{\begin{array}{l}{{d v_{t}=\left(-v_{t}(v_{t}-\lambda)(v_{t}-1)+I_{e x t}- w_{t}\right)\ d t+\sigma_v d W^v_{t},}}\\ 
{{d w_{t}=\left(-a w_{t}+b v_{t}\right)\ d t + \sigma_w dW^w_t}}.
\end{array}\right. 
\end{align}
The variables $v_t$ and $w_t$ represent the membrane potential of the neuron and the adaptation variable at time $t \geq 0$, respectively. $(W_t^v)_{t \geq 0},\,(W_t^w)_{t \geq 0}$ are two independent Brownian motions which represent the noise on the membrane potential and the adaptation variable. The positive parameters $\sigma_v$ and $\sigma_w$ control the respective amounts of noise on these variables. 

Given \eqref{eq:FN}, we define the vector field $G: \mathbb{R}^2 \to \mathbb{R}^2$ by the formulas
\begin{equation}\label{eq:F-renorm}
		G(v,\,w) \defe (G_1(v, w), G_2(v, w)),
\end{equation}
\begin{equation}\label{eq:G1}
G_1(v,w)\defe	-v(v - \lambda)(v - 1) -  w+I_{ext}
\end{equation}
\begin{equation}\label{eq:F2}
G_2(v,w)\defe-a w + b v.
\end{equation}

The curve in the $(v,\,w)$ plane of equation $G_1(v,w)=0$ (respectively $G_2(v,w)=0$) is called the $v$-nullcline (respectively the $w$-nullcline).

$\lambda$, $I_{ext}$, $a>0$ and $b$ control the shapes of the $v$- and $w$-nullclines. $I_{ext}$ models the intensity of a possible injected current, whose effect is to shift the $v$-nullcline up or down. When considering networks of neurons, each neuron receives, besides $I_{ext}$, another current (called the recurrent current) which is the sum of the currents produced by the neurons to which it is connected.
The FitzHugh--Nagumo model thus depends on the six parameters $\lambda,\, I_{ext},\, a,\, b,\, \sigma_v,\, \sigma_w$.

We next consider $N$ such neurons. The state of the $i$th neuron, $i=1,\cdots,N$, is the pair $(v^{i,N}_t, \, w^{i,N}_t)$. We assume that the six parameters $\lambda,\, I_{ext},\, \sigma_v,\, \sigma_w,\, a,\, b$ are the same for all $N$ neurons\footnote{This may seem a bit restrictive since one may expect some variability in the values of the parameters. But the model could be extended to the case where the six parameters are each i.i.d. with distributions that have first- and second-order moments. See \cite{gast_neural_2024} for an example of introducing parameter variability in neuronal networks and mean-field equations.}. These $N$ neurons are all connected to each other by synapses which we assume to be of the electrical type\footnote{There is another type of synapse, called chemical. But it is not considered here.}. We summarise our assumptions on the single-neuron model parameters as follows:

\begin{assumption}[Single neuron model parameters]\label{hyp:isolatedneuron}
	We assume that $\sigma_v,\sigma_w, a > 0$.
\end{assumption}
\subsection{The Microscopic Model (MiMo)}
Consider neurons $i$ and $j$, for $i,\, j \in \{1,\cdots, N\}$, with $i \neq j$. We say that they are connected by an electrical synapse (also called a gap junction) if the effect of neuron $j$ on the membrane potential $v^{i,N}_t$ of neuron $i$ is to produce a current
\begin{equation}\label{eq:elecsynapse}
I_{i  \leftarrow j} (t) := {-}\frac{J}{N} (v^{i,N}_t - v^{j,N}_t),
\end{equation}
where $J$ is a positive constant with the dimension of a conductance. This is a somewhat simplified version of the electrical synapse models in \cite{baladron_mean-field_2012}.

We consider $2N$ independent Brownian motions $(W^{i,v}_t)_{t \geq 0}, (W^{i,w}_t)_{t \geq 0}$ for $1 \leq i \leq N$ and write the MiMo equations:
\begin{align*}\label{eq:elecMiMo}\tag{MiMo}
\left\{
\begin{array}{l}
d v^{i,N}_{t}=\left(G_1(v^{i,N}_{t},w^{i,N}_{t}) {-} \frac{J}{N} \sum_{j} (v^{i,N}_t - v^{j,N}_t) \right)\ d t+\sigma_v d W^{i,\,v}_t\\
d w^{i,N}_{t}= G_2(v^{i,N}_{t},w^{i,N}_{t})\ d t + \sigma_w dW^{i,\,w}_t,
\end{array}\right. 
\end{align*}
for $i = 1, \cdots, N$, with initial conditions $(v^{i,N}_0,w^{i,N}_0)$.
\begin{remark}\label{rem:recurrent-e}
Note that the summation in the first equation of \eqref{eq:elecMiMo} is extended to all indices $j$, even though we assumed $j \neq i$. This makes no difference, since by \eqref{eq:elecsynapse} the contribution of the term corresponding to $j=i$ is zero. 
\end{remark}

\begin{definition}
	We denote by \[\params = (\lambda,\, I_{ext},\, b,\, \sigma_v,\, \sigma_w,\, a,\, J)\in\mathbb R^3\times\mathbb (R^+_*)^3\times\mathbb R_+ := \mathcal V_{\boldsymbol \theta}\]
	the model parameters.
\end{definition}

\begin{assumption}[hypotheses on the parameters of the MiMo model]\label{hypo:1}\ \\
	The $2N$ Brownian motions $(W^{i,v}_t,\,W^{i,w}_t)$, $1 \leq i \leq N$, are mutually independent. The initial conditions $(v_0^{i,N}$, $w_0^{i,N})$ are i.i.d. random variables with distributions independent of $N$. They have moments of order two and are also independent of the Brownian motions. 
\end{assumption}

The authors of \cite{colombani_propagation_2023} prove that, under our assumptions, the following holds.

\begin{propositionstar}\label{prop:MiMowellposed}
Granted hypotheses \ref{hyp:isolatedneuron} and \ref{hypo:1}, the SDEs \eqref{eq:elecMiMo}  have unique pathwise solutions on all time intervals $0 \leq t \leq T$. 
\end{propositionstar}
\subsection{The Mesoscopic Model (MeMo)}\label{section:memo}
We now let $N$ tend to infinity and consider the mean-field equations (we omit the initial conditions $(v_0,\,w_0)$, but see assumption \ref{hypo:2} below), which are McKean--Vlasov equations:
\begin{align*}\label{eq:mf-elecMeMo}\tag{MKV}
\left\{
\begin{array}{l}
d v_{t}=\left(G_1(v_t,w_t) {-} J \cdot (v_t - \mathbb{E}[v_t]\right)) d t+\sigma_v d W^v_{t}\\ 
d w_{t}=G_2(v_t,w_t)\ d t + \sigma_w dW^w_t.
\end{array}\right. 
\end{align*}
We note that the right-hand side is a function of the law $\mu$ of the solution through the term $\mathbb E[v_t]$.  

\noindent
We complement assumption~\ref{hypo:1} by the following. 
\begin{assumption}[hypotheses on the parameters of the MeMo model]\label{hypo:2}\ \\
The processes $(W^v_t)$ and $(W^w_t)$ are independent Brownian motions, and the initial conditions $(v_0,\, w_0)$ have the same distributions as $(v_0^i,\,w_0^i)$ in assumption \ref{hypo:1} and are independent of the two Brownian motions $(W^v_t)$ and $(W^w_t)$.
\end{assumption}

Using the fact that the $v$-part of the drift of the FitzHugh--Nagumo model is one-sided Lipschitz, the authors of \cite{bossy_clarification_2015} prove that, under assumption \ref{hypo:2}, equations \eqref{eq:mf-elecMeMo} are well-posed\footnote{In fact, this is done in the case of a slightly different model where neurons are connected by chemical synapses. It is not difficult to extend this result to the case of electrical synapses.}. We state this as a proposition.

\begin{proposition}\label{prop:MeMowellposed}
Granted assumption~\ref{hypo:2}, equations \eqref{eq:mf-elecMeMo} have unique pathwise solutions on all time intervals $[0,T]$ with $T\geq0$. 
\end{proposition}

These mesoscopic mean-field (McKean--Vlasov) equations are important because they are the limit of the microscopic equations as $N \to \infty$. This is also proved in \cite{bossy_clarification_2015}.

Our goal is to use Equations \eqref{eq:mf-elecMeMo} to predict the behaviour of the solutions to \eqref{eq:elecMiMo}, \ie to understand how the law of their solutions changes as parameters such as $J,\, \sigma_v,\,\sigma_w,\,\lambda$, etc., vary. To do this, we consider the nonlinear Fokker--Planck equation corresponding to \eqref{eq:mf-elecMeMo} and study its bifurcation diagram. A natural first step in this direction is to look for equilibria, \ie stationary solutions to the nonlinear Fokker--Planck equation.

\subsection{The linearised MeMo}

In order to establish the existence of stationary solutions to the McKean--Vlasov equations~\eqref{eq:mf-elecMeMo}, we replace the scalar term $\mathbb{E}[v_t]$ by a real parameter $\alpha$, thereby obtaining the so-called linearised McKean--Vlasov equations, and prove that they have a unique stationary solution. We prove that this stationary solution has a density w.r.t. the Lebesgue measure $dx$ which is a continuous function of $\alpha$. We then prove that one can find values of $\alpha$ such that the resulting density solves the McKean--Vlasov equations \eqref{eq:mf-elecMeMo}. This is the subject of section~\ref{section:stationary}.

We thus consider the set of equations
\begin{equation}\label{eq:EC}
	\left\{
	\begin{array}{l}
		d v_{t}=\left(G_1(v_t,w_t) {-} J \cdot (v_t - \alpha)\right) d t+\sigma_v d W^v_{t},\\
		d w_{t}=G_2(v_t,w_t)\ d t + \sigma_w dW^w_t\\
	\end{array}\right. 
\end{equation}
with $\alpha \in \mathbb{R}$.
We call these equations the \emph{linearised} McKean--Vlasov equations.
We denote by $G_1^\alpha$ the $v$-drift:
\begin{equation}\label{eq:G1h}
G_1^\alpha(v,w) := 
G_1(v,w) - J  \cdot(v - \alpha) ,
\end{equation}
where $G_1$ is defined by \eqref{eq:G1}.
Let $X_t=\left(v_t, w_t\right)$ be the unique pathwise solution of \eqref{eq:EC} (whose existence is guaranteed by proposition~\ref{prop:EC} below) and consider its density $p(x,t)$. The associated Fokker--Planck equation reads:
\begin{equation*}\label{eq:dtmu}\tag{FP}
\partial_t p=\mathbf{F}_\alpha^{\params} p:=\frac{\sigma_v^2}{2}\partial_v^2p +
\frac{\sigma_w^2}{2}\partial_w^2 p -\partial_v\left(G_1^\alpha p\right)-\partial_w\left(G_2 p\right).
\end{equation*}
The formal adjoint $\mathbf{F}_\h^{\params\,*}$ of $\mathbf{F}_\h^{\params}$
is given by
\begin{equation}\label{eq:lhs}
\mathbf{F}_\h^{\params\,*} \varphi\defe\frac{\sigma_v^2}{2} \partial_v^2 \varphi+\frac{\sigma_w^2}{2} \partial_w^2 \varphi+G_1^\h \partial_v \varphi+G_2 \partial_w \varphi
\end{equation}
 for all $\varphi \in C_c^{\infty}\left(\mathbb R^2\right)$ (set of infinitely differentiable functions with compact support).
It is also called the infinitesimal generator of the Markov process $(X_t)_{t \geq0}$ solution to \eqref{eq:EC}.

\

When the context is clear, we write simply $\mathbf{F}_\h$ (resp. $\mathbf{F}_\h^*$) for $\mathbf{F}_\h^{\params}$ (resp. $\mathbf{F}_\h^{\params\,*}$).

\subsection{Nonlinear Fokker--Planck equation}
Let
\begin{equation}\label{eq:Thetae}
\barv(p) := \int_{\mathbb R^2} v\, p(v,w)\,dv\,dw.
\end{equation}
In general, we consider the nonlinear operator $\mathbf{F}_{\barv(\cdot)}$ associated with the nonlinear Fokker--Planck equation corresponding to the MeMo equations, which reads
\begin{equation*}\label{eq:nlFP}\tag{NLFP}
\partial_t p=\mathbf{F}_{\barv(p)} p\defe\frac{\sigma_v^2}{2}\partial_v^2p +
\frac{\sigma_w^2}{2}\partial_w^2 p -\partial_v\left(G_1^{\barv(p)} p\right)-\partial_w\left(G_2 p\right).
\end{equation*}
\section{Statement of the problem}\label{section:problem}
Having recalled a number of results on the existence of solutions to the MeMo equations for networks of infinitely many FitzHugh--Nagumo neurons, our goal is to explore whether these equations can be used to make predictions about the behaviour of the solutions to the MiMo equations for networks of a \emph{finite}, albeit large, number of such neurons. Questions we may want to ask about these solutions include: for what range of parameter values does the network exhibit oscillations, at which frequencies, and how does the frequency vary as these parameter values change?

A brute-force approach is of course possible: one could solve the MiMo equations for many values of the parameters and observe the corresponding behaviours of the solutions. The main reason for not doing this is that it would not reveal what is actually happening, namely, that the solutions to the MeMo equations are undergoing, or are close to, a bifurcation.

What we propose instead is to perform a bifurcation analysis of the MeMo equations \eqref{eq:mf-elecMeMo} or, more precisely, of their corresponding nonlinear Fokker--Planck equation \eqref{eq:nlFP}. The solutions are probability laws in only two variables, the pair $(v, w)$, and hence the corresponding PDE is two-dimensional. In this case, we can use a broad range of well-established techniques to study its local bifurcations. In order to use these techniques, we must first study the existence of equilibria of the PDE. These are the stationary laws (solutions) to the MeMo equations.

Once we have proved the existence of such solutions, we must establish the existence of a local centre manifold \cite{haragus_local_2010} at each equilibrium in order to reduce the space of solutions to a finite-dimensional one, with dimension equal to the number of purely imaginary eigenvalues of a linearised version of the nonlinear Fokker--Planck operator. Once this is done, numerical techniques can safely be used to explore the local bifurcations at these stationary points.
\section{Statement of the results}\label{section:results}
We have obtained five main results, three theoretical and two numerical. The first theoretical result, proved in section~\ref{section:stationary}, is the existence of a stationary measure for the MeMo equations \eqref{eq:mf-elecMeMo}, \ie a stationary solution to the corresponding nonlinear Fokker--Planck equation \eqref{eq:nlFP}:
\begin{theorem}[Existence of an invariant distribution]\label{theo:invvlasovelec}
	For each parameter $\params$, equation~\eqref{eq:mf-elecMeMo} has at least one invariant distribution with density denoted $p_\infty^{\params}$.
\end{theorem}
The second theoretical result is the proof in section~\ref{section:centermanifold} of the existence of a centre manifold at one of these stationary solutions for the nonlinear Fokker--Planck equation \eqref{eq:nlFP}. This result is technical but is needed to justify the numerical approach presented in section~\ref{section:numerics}.

Let $p_\infty^0$ denote $p_\infty^{\params_0}$ for a fixed parameter $\params_0$.
The key to the centre manifold result is the study of the semigroup generated by the associated operator $\mathbf{F}^{\params_0}_{\barv\left(p_\infty^{0}\right)}$. We study \eqref{eq:nlFP} near a stationary density $p_\infty^{0}$. We find:
\begin{equation*}
\begin{array}{lll}
\dot{q} &=  \mathbf{F}^{\params_0+\rho}_{\barv\left(p_\infty^{0}+q\right)} (p_\infty^{0}+q) = \mathbf F^{\params_0}_{\barv\left(p_\infty^{0}\right)} q + \mathbf{B}^{\params_0} q + \mathbf{R}(q,\rho) \\
&q + p_\infty^{0} \geq 0, \ \ q(x,t)  \in \ker \int_{\mathbb R^2},\ \forall t \geq 0,
\end{array}
\end{equation*}
where $\mathbf B^{\params_0}$ is the linear operator defined by \eqref{eq:Be} and $\mathbf R$ is a nonlinear  smooth operator.
In theorem~\ref{theo:totalanalytic}, we establish that the linear operator
\[
\mathbf L \defe \mathbf F^{\params_0}_{\barv\left(p_\infty^{0}\right)} + \mathbf{B}^{\params_0} \defe \mathbf F_{\barv(p_\infty)}+\mathbf B
\]
with domain $$\mathcal Z^{\params_0} := D(\mathbf F^{\params_0}_{\barv(p_\infty)})  \cap \ker\int_{\mathbb R^2}$$ generates an analytic and compact $C_0$-semigroup on $$\mathcal X^{\params_0} := L^2(e^{\Phi^{\params_0}}) \cap \ker\int_{\mathbb R^2},$$ where $\Phi^{\params_0}$ is the potential defined in section~\ref{subsec:adjoints}, Equation~\eqref{eq:Phi}. $D(\mathbf F_{\barv(p_\infty)}^{\params_0}) $ is the Hilbert space  $\mathbf{S}^{-1} H^2(e^{-\Phi^{\params_0}})$, and $\mathbf S$ (defined in lemma~\ref{lem:isometry}) is a one-to-one isometry between $L^2(e^{\Phi^{\params_0}})$ and $L^2(e^{-\Phi^{\params_0}})$.

This theorem gives important information about the spectrum $\Sigma = \Sigma_+ \cup \Sigma_0 \cup \Sigma_-$ of $\mathbf L$, decomposed according to its real part; in particular, it shows that
the set $\Sigma_0$ consists of a finite number of purely imaginary eigenvalues with finite algebraic multiplicities.

As a consequence (see \cite{haragus_local_2010}), we can define the spectral projection $\mathbf P_0 \in \mathcal L(\mathcal X)$ corresponding to $\Sigma_0$ by the Dunford integral. Then
\[
\mathbf P_0^2 = \mathbf P_0 \quad \mathbf P_0 \mathbf L u= \mathbf L \mathbf P_0 u \quad \forall u \in \mathcal Z,
\]
and the range $\mathcal E_0:=\text{\rm Im} \mathbf P_0$ is finite dimensional since $\Sigma_0$ contains a finite number of eigenvalues with finite algebraic multiplicities. We also have $\mathbf P_0 \in \mathcal L(\mathcal X, \mathcal Z)$. 
We classically define a second projection $\mathbf P_h \defe \text{Id} - \mathbf P_0$ which also satisfies 
\[
\mathbf P_h^2 = \mathbf P_h \quad \mathbf P_h \mathbf L u= \mathbf L \mathbf P_h u \quad \forall u \in \mathcal Z,
\]
and $\mathbf P_h \in \mathcal L(\mathcal X) \cap  \mathcal L(\mathcal Z)$.
Next we consider the spectral subspaces associated with these two projections:
\[
\mathcal E_0 = \text{\rm im }\mathbf P_0 = \ker \mathbf P_h \subset \mathcal Z, \quad \mathcal X_h = \text{\rm im }\mathbf P_h =   \ker \mathbf P_0
\]
which provides a decomposition of $\mathcal X$ into invariant subspaces,
\[
\mathcal X = \mathcal E_0 \oplus \mathcal X_h.
\]
We also set 
\[
\mathcal Z_h \defe \mathbf P_h \mathcal Z \subset \mathcal Z,
\]
and denote by $\mathbf L_0$ and $\mathbf L_h$ the restrictions of $\mathbf L$ to $\mathcal E_0$ and $\mathcal Z_h$, respectively,
\[
\mathbf L_0 \in  \mathcal L(\mathcal E_0),\ \mathbf L_h \in \mathcal L(\mathcal Z_h,\mathcal X_h).
\]
An immediate consequence of these definitions is that the spectrum of $\mathbf L_0$ is $\Sigma_0$ and the
spectrum of $\mathbf L_h$ is $\Sigma_+ \cup \Sigma_-$.
We prove in section~\ref{subsec:lcm}:

\begin{theorem} \label{theo:center}
There exists a map $\boldsymbol \Psi \in C^\infty(\mathcal E_0\times\mathcal V_{\boldsymbol \theta}, \mathcal Z_h)$ and a neighbourhood $\mathcal V \times \mathcal {W}$ of $0\times0_7$ in $\mathcal Z\times\mathbb{R}^7$ such that
\begin{equation*}
\boldsymbol \Psi(0,0) \defe 0, \quad D\boldsymbol \Psi(0,0) = 0,
\end{equation*}
and such that, for $\rho \in\mathcal {W}$, the manifold 
\[
\mathcal C_0(\rho) = \{ q_0 + \boldsymbol \Psi(q_0,\rho) \, ; \, q_0 \in \mathcal E_0 \}
\]
has the following properties
\begin{enumerate}
\item $\mathcal C_0(\rho)$ is locally invariant, \ie if $q$ is a solution of \eqref{eq:ourse} and hence of \eqref{eq:locale} satisfying $q_0 \in \mathcal C_0(\rho)\cap\mathcal V$ and $q_t \in \mathcal V$ for all $t \in  [0,T]$, then $q_t \in \mathcal C_0(\rho)$ for all $t \in[0,T]$.
\item $\mathcal C_0(\rho)$ contains the set of bounded solutions of \eqref{eq:locale} staying in $\mathcal V$ for all $t \in\mathbb R$, \ie if
$q$ is a solution of \eqref{eq:locale}  satisfying $q_t \in  \mathcal V$ for all $t \in  \mathbb R$, then $q_0 \in \mathcal C_0(\rho)$.
\end{enumerate}
\end{theorem}
Let us briefly explain how to use the previous theorem in the case of a Hopf bifurcation. Assume that for some parameter $\params_H$, the centre eigenspace satisfies $\Sigma_0 = \{\pm i\omega_H\}$, with $\omega_H>0$ and simple multiplicity. We thus obtain a two-dimensional locally invariant manifold, and the dynamics of the nonlinear Fokker--Planck equations reduce to a two-dimensional ODE when $q_0\in\mathcal C_0$. We can compute its Taylor expansion to prove the existence (and the stability) of periodic orbits. More precisely, the flow on the manifold is conjugate to that of
\[
\dot z = z(c_H\cdot(\params-\params_H)+i\omega_H + d_H|z|^2)\in\mathbb C
\]
where $c_H\in\mathbb C^{7},\,d_H\in\mathbb C$ are expressed as functions of $\mL, \mR$ in \cite{haragus_local_2010}[example 3.4.2]. In particular, if $c_H$ and $d_H$ are both nonzero, there are periodic orbits for $\params$ close to $\params_H$, with period close to $2\pi/\omega_H$.

The third theoretical result is the proof in section~\ref{sect:gpls} of a principle of
linearised stability. It states that a solution starting near a stationary solution to the nonlinear Fokker--Planck equation \eqref{eq:nlFP} converges exponentially fast to this stationary solution, provided a suitable hypothesis on the spectrum is satisfied.

The statement of this result uses the idea of interpolation spaces. Let $1 < r < \infty$ and consider the real interpolation space $(\mathcal X, \mathcal Z)_{1-1/r,r}$ whose norm\footnote{There are other possible definitions of this norm, see, e.g. \cite{pruss_moving_2016}[Chapter 3.]} is defined by
\[
\| x \|_{(\mathcal X, \mathcal Z)_{1-1/r,r}} = \left(\int _{0}^{\infty }\left(t^{-(1 -1/r)}K(t,x)\right)^{r}\frac{dt}{t}\right)^{1/r},
\]
where
\[
K(t,x):=\inf \left\{\|{}x_{0}\|{}_{\mathcal X}+t\|{}x_{1}\|{}_{\mathcal Z}:x=x_{0}+x_{1},\;x_{0}\in \mathcal X,\;x_{1}\in \mathcal Z\right\}
\]

\begin{proposition}\label{prop:stability}
Let $p_\infty$ be a stationary distribution and assume that the spectrum of $\mL$ satisfies $\Sigma(\mL)  \subset \{z \in \mathbb C, \text{Re} (z) < 0\}$. Then $p_\infty$ is exponentially stable in $(\mathcal X,\mathcal Z)_{1-1/r,r}$: there exists $\delta > 0$ such that the unique solution $p_t$ to  \eqref{eq:nlFP} with initial value $p_0 \in (\mathcal X,\mathcal Z)_{1-1/r,r}$ satisfying
$\| p_0 - p_\infty \|_{(\mathcal X,\mathcal Z)_{1-1/r,r}} < \delta$ exists on $\mathbb R_+$ and converges at an exponential rate in $(\mathcal X,\mathcal Z)_{1-1/r,r}$ to $p_\infty$ as $t \to \infty$.
\end{proposition}

In particular, the convergence holds for the norm of $\mathcal X$ by continuous injection.

\

Finally, the solutions of \eqref{eq:nlFP} found in theorem~\ref{theo:center} and proposition~\ref{prop:stability} are weak solutions of \eqref{eq:nlFP} and therefore correspond to the laws of solutions of \eqref{eq:mf-elecMeMo}. This is not completely obvious, so we provide a short proof.

\begin{proposition}\label{prop:uniqueFP}
	The solutions of \eqref{eq:nlFP} found in theorem~\ref{theo:center} and proposition~\ref{prop:stability} are the weak solutions of \eqref{eq:nlFP} in the sense that (see \eqref{eq:lhs} for the expression of $\mF_{\barv(\mu)}^*$)
	\[
	\mu_t(\phi)-\mu_0(\phi) = \int_0^t \int_{\mathbb R^2}\mF_{\barv(\mu_s)}^*\phi d\mu_sds
	\]
	for all $\phi\in C^\infty_c(\mathbb{R}^2)$ and for almost all $t\in[0,T]$, where $\mu_t = p(t,x)\,dx$.
\end{proposition}

Last but not least, we have obtained two series of numerical results: the first is the construction of parts of the bifurcation diagram of the nonlinear Fokker--Planck equation \eqref{eq:nlFP} in section~\ref{section:numerics}; the second is the use of this bifurcation diagram in section~\ref{section:predictions} to predict behaviours of the finite-size network, \ie of the solutions to the MiMo equations.
\section{Stationary solutions to the MeMo equations}\label{section:stationary}
Stationary solutions to the MeMo equations are important in their own right and for our upcoming bifurcation analysis of these equations. Previous results for the electrical model were obtained by Mischler, Qui\~ninao and Touboul \cite{mischler_kinetic_2016} in the case $\sigma_w=0$ and by Colombani and Le Bris \cite{colombani_propagation_2023} in the case $\sigma_w \neq 0$.
We first establish the existence of a Lyapunov function
\begin{equation}\label{eq:V}
	V(x):=\|x\|^2=v^2+w^2
\end{equation}
for the generator $\mathbf{F}_\h^*$ defined by \eqref{eq:lhs}.
\begin{lemma}\label{lem:lyapunovLhs}
Grant assumption~\ref{hyp:isolatedneuron}.
We have
\[
\mathbf{F}_\h^* V \leq C_\h -\beta V
\]
for some positive constants $C_\h$ (continuously depending upon the parameter $\h$) and $0<\beta<\frac{3a}{2}$.
\end{lemma}
\begin{proof}
Let $G_\h=(G_1^\h,G_2): \mathbb{R}^2 \rightarrow \mathbb{R}^2$ be the drift of \eqref{eq:EC}. $G_1^\h$ and $G_2$ are defined by \eqref{eq:G1h} and \eqref{eq:F2}, respectively. 
From $\mathbf{F}_\h^* V(x)=\sigma_v^2+\sigma_w^2+2\left\langle G_\h(x), x\right\rangle
$,
we find
\[
\begin{aligned}
	\mathbf{F}_\h^* V
	={}&-2v^4+2(\lambda+1)v^3
	-2(\lambda+J)v^2\\
	&+2(I_{\rm ext}+J\h)v
	+2(b-1)vw
	-2aw^2\\
	&+\sigma_v^2+\sigma_w^2.
\end{aligned}
\]
From Young inequality
\[
2|\lambda+1||v|^3
\leq \frac12v^4+2(\lambda+1)^4,
\]
\[
2|I_{\rm ext}+J\alpha||v|
\leq \frac12v^2+\frac12(I_{\rm ext}+J\alpha)^2,
\]
\[
2|b-1||v||w|
\leq \frac a2w^2+\frac{2(b-1)^2}{a}v^2.
\]
Hence
\[
\begin{aligned}
	\mathbf{F}_\h^* V+\beta V
	\leq{}&
	-\frac32v^4+\left[
	\frac12-2(\lambda+J)
	+\frac{2(b-1)^2}{a}
	+\beta
	\right]v^2-\left(\frac{3a}{2}-\beta\right)w^2\\
	&+2(\lambda+1)^4
	+\frac12(I_{\rm ext}+J\h)^2
	+\sigma_v^2+\sigma_w^2.
\end{aligned}
\]
Let
\[
K_\beta
\defe
\frac12-2(\lambda+J)
+\frac{2(b-1)^2}{a}
+\beta.
\]
If \(K_\beta\geq0\), then
\[
-\frac32v^4+K_\beta v^2
\leq \frac{K_\beta^2}{6},
\]
because
\[
\sup_{x\geq0}\left(-\frac32x^2+K_\beta x\right)
=\frac{K_\beta^2}{6}.
\]
Hence, for
\[
0<\beta<\frac{3a}{2},
\]
we can choose for $C_\alpha$ the quantity
\[
{
	\frac{K_\beta^2}{6}
	+2(\lambda+1)^4
	+\frac12(I_{\rm ext}+J\alpha)^2
	+\sigma_v^2+\sigma_w^2
}
\]
if \(K_\beta\geq0\). Finally, we can choose the constant
\[
{
	C_\alpha\defe
	\frac{(K_\beta^+)^2}{6}
	+2(\lambda+1)^4
	+\frac12(I_{\rm ext}+J\alpha)^2
	+\sigma_v^2+\sigma_w^2,
}
\]
where
\[
K_\beta^+=\max(K_\beta,0).
\]
Hence, we find
\[
{
	\mathbf{F}_\h^* V+\beta V\leq C_\h,
	\qquad
	0<\beta<\frac{3a}{2},
}
\]
where $C_\h$ depends continuously on the parameter $\h$.
\end{proof}

We next prove that equations \eqref{eq:EC} are well-posed. Although this is a well-known fact, we provide a quick proof (see also \cite{colombani_propagation_2023}).
\begin{proposition}\label{prop:EC}
Granted assumption~\ref{hyp:isolatedneuron}, equations \eqref{eq:EC} have unique pathwise solutions on all time intervals $[0,T]$ provided that $\mathbb E(\| X_0\|^2)<\infty$. In this case, for all $t\geq 0$, $\mathbb E(\|X_t\|^2)<\infty$. {Let $\mu_t^\alpha$ be the law of this solution.}
\end{proposition}
\begin{proof}
See appendix~\ref{app:sde}.
\end{proof}   

We now turn to the problem of the existence, uniqueness and regularity of stationary solutions to \eqref{eq:EC}.
We first prove existence and uniqueness.
\begin{proposition}[Stationary solution to the linear McKean--Vlasov equations]\label{prop:invdistrib}
Granted assumptions~\ref{hyp:isolatedneuron} and \ref{hypo:2},
Equation~\eqref{eq:EC} has a unique invariant distribution $\mu_\infty^\h$, with density $p^\h_{\infty}$, such that $\int_{\mathbb{R}^2} V d\mu^\h_\infty < \infty$. For all $p\geq 1$ and $f\in L^p(\mu^\h_\infty)$:
\begin{equation}\label{eq:Lpconv}
	\int_{\mathbb R^2} \left|\mathbb{E}_{y} [f\left(X_t\right)]-\int f d\mu ^\h_{\infty}\right|^p d\mu^\h_\infty(y) \to 0\quad\text{ as }t\to\infty,
\end{equation}
where $(X_t)$ is the solution to \eqref{eq:EC}.
\end{proposition}
\begin{proof}
By lemma~\ref{lem:lyapunovLhs}, we have
\begin{equation*}
	\mathbf{F}_\h^* V \leq C_\h - \beta V 
\end{equation*}
for some positive constants $C_\h$ and $\beta$.
The Markov semigroup $\mT(t)f(y)\defe\mathbb E[f(X_t)|X_0=y]=\mathbb E_y[f(X_t)]$ on $C_b(\mathbb R^2)$ has weak generator $\mF_\h^*$.
By Khas'minskii's theorem,  \cite[Chapter 4]{khasminskii_stochastic_2012} and \cite[theorem 8.1.20]{lorenzi_analytical_2006}, we obtain the existence of a stationary measure $\mu^\h_\infty$ for \eqref{eq:EC}.
This invariant measure is necessarily unique by \cite[theorem 8.1.15]{lorenzi_analytical_2006}, has a density $p^\h_{\infty}$ which is positive almost everywhere \wrt the Lebesgue measure \cite[proposition 8.1.5]{lorenzi_analytical_2006}. 
Furthermore, $\mT(t)f$ tends to $\int_{\mathbb R^2} f d\mu^\h_\infty$ in $L^p(\mu^\h_\infty)$ as $t\to\infty$, according to \cite[theorem 8.1.16]{lorenzi_analytical_2006}.
\end{proof}

\begin{remark}\label{rem:Thetaok}
	Note that the first part of the proposition implies, by Cauchy-Schwarz, that $\barv(p^\h_\infty )$ in \eqref{eq:Thetae} is well-defined.
\end{remark}
\begin{remark}
The  $L^p$ convergence in \eqref{eq:Lpconv} can be upgraded to pointwise convergence. We do not prove this result here since it is not used later.
\end{remark}
We next consider the properties of the mapping $\h \to p^\h_\infty$ and prove that it is continuous.
We first prove that the function $V$ defined in lemma~\ref{lem:lyapunovLhs} belongs to $L^1(\mu^\h_\infty)$.
\begin{lemma}\label{lem:Ephi}
	\begin{equation*}\label{eq:upper-bound}
	\int_{\mathbb R^2} V \,d\mu_\infty^\h \leq \frac{C_\h}{\beta}.
	\end{equation*}
\end{lemma}
\begin{proof}
This is a consequence of lemma~\ref{lem:lyapunovLhs} and \cite[theorem 2.3.2]{bogachev_fokkerplanckkolmogorov_2015}.
\end{proof}
We return to the study of the mapping $\h \to p^\h_\infty$ and establish the following lemma.
\begin{lemma}\label{lem:tight1}
	Let $U_{\h_0}$ be an open bounded interval containing some $\h_0 \in \mathbb R$.
	The family of measures $(p_\infty^\h dx)_{\h\in U_{\h_0}}$ is uniformly tight.
\end{lemma}
\begin{proof}
	Let $C_0=\sup_{\h \in U_{\h_0}} C_\h$. By the proof of lemma~\ref{lem:lyapunovLhs}, this is a finite quantity {because $\h\to C_\h$ is continuous on $\bar U_{\h_0}$.}
	 By lemma~\ref{lem:Ephi} we have $\int V p_\infty^\h\leq C_\alpha /\beta$. The proof follows from
	\[
	\int_{\{V\geq K\}} p_\infty^\h \leq \frac{1}{K}\int_{\mathbb R^2} V p_\infty^\h \leq\frac{C_\alpha}{K\beta}
	\]
	 for $0<K$ and the compactness of $\{x \in \mathbb{R}^2 \, | \,V(x)\leq K\}$ for $K<\infty$.	
\end{proof}
From there it follows that:
\begin{proposition}\label{prop:phcontinuous}
The mapping $\h \rightarrow p^\h_{\infty}$  is  continuous in $L^1(\mathbb{R}^2)$.
\end{proposition}
\begin{proof}
We apply \cite[proposition 3.7.4]{bogachev_fokkerplanckkolmogorov_2015}.
The diffusion matrix ${\rm diag}(\sigma_v^2/2,\sigma_w^2/2)$ 
is uniformly elliptic by assumption~\ref{hyp:isolatedneuron}.  Moreover the coefficients $G_1^\h$ and $G_2$, being polynomials in $(v,w,\alpha)$, are continuous \wrt $\h$ in $L^1(B)$ for every ball $B$ of $\mathbb R^2$.
 Since the family of measures $(p^\h_\infty\,dx)$ is uniformly tight by lemma~\ref{lem:tight1}, we can apply \cite[proposition 3.7.4]{bogachev_fokkerplanckkolmogorov_2015}: the mapping $\h \rightarrow p^\h_{\infty}$ with values in $L^1\left(\mathbb{R}^2\right)$ is continuous.
\end{proof}
 As a consequence we have
\begin{corollary}\label{cor:vcont}
The function $$\h \rightarrow \int_{\mathbb{R}^2}  x_1\, p^\h_{\infty}(x) dx=\barv(p^\h_\infty)$$ is continuous.
\end{corollary}
\begin{proof}
By remark~\ref{rem:Thetaok}, we know that $\int_{\mathbb{R}^2} x_1 p^\h_{\infty}(x) d x$ exists for all $\h$. 
Consider now $\alpha_0 \in \mathbb{R}$ and a sequence $\left(\alpha_n\right)_{n \geq 0}$ converging to $\alpha_0$. We prove that $\lim _{n \rightarrow \infty} \barv(p^{\h_n}_\infty)=\barv(p^{\h_0}_\infty)$. 
By Cauchy-Schwarz  we have:
$$
\left|\int_{\mathbb{R}^2} x_1 p^\h_{\infty}(x) d x\right| \leq\left(\int_{\mathbb{R}^2} x_1^2 p^\h_{\infty}(x) d x\right)^{1 / 2}.
$$
By lemma~\ref{lem:Ephi}, we have
\begin{equation*}
	\int_{\mathbb{R}^2} x_1^2 p^\h_{\infty}(x) d x \leq \int_{\mathbb{R}^2} V p^\h_{\infty} \leq \frac{C_\h}{\beta}.
\end{equation*}
By Cauchy-Schwarz, we write
\begin{multline*}
\left| \int_{\mathbb{R}^2} x_1\left(p^{\h_n}_{\infty}(x)-p^{\h_0}_{\infty}(x)\right) d x\right| \leq 
 \left(\int_{\mathbb{R}^2}x_1^2\left|p^{\h_n}_{\infty}(x)-p^{\h_0}_{\infty}(x)\right| d x\right)^{1 / 2} \times\norm{p^{\h_n}_{\infty}-p^{\h_0}_{\infty}}_{L^1(\mathbb R^2)}^{1 / 2}.
\end{multline*}
The first term on the right-hand side of the last inequality can be bounded above as follows (using lemma~\ref{lem:Ephi} again):
$$
\int_{\mathbb{R}^2}x_1^2\left|p^{\h_n}_{\infty}(x)-p^{\h_0}_{\infty}(x)\right| d x \leq
\frac{2C}{\beta}
$$
for some positive constant $C$. By proposition~\ref{prop:phcontinuous},
$$
\lim _{n \rightarrow \infty}\norm{p^{\h_n}_{\infty}-p^{\h_0}_{\infty}}_{L^1(\mathbb R^2)}=0.
$$
This proves the corollary.
\end{proof}

In order to prove the existence of an invariant distribution for \eqref{eq:mf-elecMeMo}, we need the following lemma.
 \begin{lemma}\label{lemma:estimate}
 For $\alpha$ sufficiently large, let $x_\h:=(v_\h,w_\h)$ denote the unique equilibrium of the drift of \eqref{eq:EC}. Then there exists $\tilde\beta$, $0 < \tilde\beta < a$, such that
\[
\int_{\mathbb{R}^2}  V(x-x_\h)p_\infty^\h(x)\,dx \leq \frac{\sigma_v^2 +\sigma_w^2}{\tilde\beta}.
\]
Here $V$ is the function defined by \eqref{eq:V}.
\end{lemma}
\begin{proof}
 It is easy to verify that for $\alpha$ sufficiently large, there exists a unique equilibrium $x_\h:=(v_\h,w_\h)$ for the drift \eqref{eq:EC}, \ie such that $G_1^\h(x_\h)=G_2(x_\h)=0$.  According to \eqref{eq:G1h}, we have $G_1^\h(v,w)= -v(v-\lambda)(v-1)- w +I_{ext} - J  (v - \alpha)$. We introduce the new variables $(X_t,\,Y_t)$ such that $v_t  = X_t+v_\h$ and $w_t=Y_t+w_\h$ so that $(X_t,Y_t)$ satisfies the SDE
\begin{equation*}
	\left\{
	\begin{array}{l}
		d X_{t}=G_1^\h(X_t+v_\h,Y_t+w_\h)+\sigma_v d W^v_{t},\\ 
		d Y_{t}=\left(b X_t-a Y_t\right)\ d t + \sigma_w dW^w_t,
	\end{array}\right. 
\end{equation*}
whose generator $\boldsymbol{\mathcal F}_\h^*$ is given by
\[
(\boldsymbol{\mathcal F}_\h^*\phi)(X,Y) = G_1^\h(X+v_\h,Y+w_\h)\partial_X\phi+(bX-aY)\partial_Y\phi+\frac{\sigma_v^2}{2}\partial_X^2\phi+\frac{\sigma_w^2}{2}\partial_Y^2\phi,
\]
for $\phi \in  C_c^{\infty}\left(\mathbb R^2\right)$. 
For $V$ defined by \eqref{eq:V},
one finds that
{
\begin{equation*}\label{eq:mathcalL}
(\boldsymbol{\mathcal F}_\h^* V+\tilde\beta V)(X,Y) = -2X^4+2B_\h X^3+(\tilde\beta-2A_\h)X^2+2(b-1)XY+(\tilde\beta-2a)Y^2 +\sigma_v^2 +\sigma_w^2
\end{equation*} 
with
\[
A_\h=3v_\h^2-2(\lambda+1)v_\h+\lambda+J,
\qquad
B_\h=\lambda+1-3v_\h.
\]
Choosing $0 < \tilde\beta < a$ we have $\tilde\beta - 2a  <0$.} Completing the square in $Y$
\[
2(b-\rho)XY+(\tilde\beta-2a)Y^2 \le \frac{(b-1)^2}{2a-\tilde\beta}X^2
\]
so that
\[
\boldsymbol{\mathcal F}_\h^* V+\tilde\beta V \le -2X^4+2B_\h X^3+\Bigl(\tilde\beta-2A_\h+\frac{(b-1)^2}{2a-\tilde\beta}\Bigr)X^2 +\sigma_v^2 +\sigma_w^2.
\]
Factor $X^2$
\[
\boldsymbol{\mathcal F}_\h^* V+\tilde\beta V \le X^2 R_\h(X) +\sigma_v^2 +\sigma_w^2,
\]
with
\[
R_\h(X)=-2X^2+2B_\h X+\Bigl(\tilde\beta-2A_\h+\frac{(b-1)^2}{2a-\tilde\beta}\Bigr).
\]
$R_\h$ has a maximum given by
\[
\max_XR_\h=\frac12 B_\h^2+\tilde\beta-2A_\h+\frac{(b-1)^2}{2a-\tilde\beta}.
\]
Now $v_\h$ is obtained by solving
\[
v_\h^3-(\lambda+1)v_\h^2+\left(\lambda+\frac ba+J\right)v_\h=I_{\rm ext}+J \alpha.
\]
Because $J >0$, if $|\alpha| \to \infty$, then $|J\alpha| \to \infty$ and $|v_\h| \to \infty$; indeed, if $v_\h$ stayed bounded, the left-hand side of the cubic equation would remain bounded whereas the right-hand side would diverge. Thus, 
$v_\h \sim (J\alpha)^{1/3}$ for $|\alpha |$ sufficiently large.
Now the key observation is that if $|v_\h| \to \infty$
\[
A_\h=3v_\h^2+O(|v_\h|) \qquad B_\h^2=9v_\h^2+O(|v_\h|),
\]
so
\[
\frac12 B_\h^2-2A_\h = -\frac32 v_\h^2+O(|v_\h|),
\]
and therefore
\[
\lim_{|J \alpha| \to \infty} \frac12 B_\h^2-2A_\h= -\infty
\]
since the quantity $\tilde\beta+\frac{(b-1)^2}{2a-\tilde\beta}$ is uniformly bounded, this means that for $|\alpha |$ sufficiently large, $\max_X R_\h$ is negative. Therefore,
\[
\boldsymbol{\mathcal F}_\h^* V+\tilde\beta V \le \sigma_v^2 +\sigma_w^2.
\]
We conclude the proof of the lemma using lemma~\ref{lem:Ephi}.
\end{proof}

We can now prove the existence of an invariant distribution for \eqref{eq:mf-elecMeMo}.
 
\begin{proof}{\bf of theorem~\ref{theo:invvlasovelec}.}
		We denote by $p_{\infty}^\h$ the invariant distribution of \eqref{eq:EC}. \eqref{eq:mf-elecMeMo} has an invariant distribution if and only if
		\[
		\barv(p^\h_\infty)= \alpha,
		\]
		where $\barv$ is defined by \eqref{eq:Thetae}.
		The left-hand side is a continuous function of $\h$ by corollary~\ref{cor:vcont}, so we appeal to the intermediate value theorem to conclude. 
		
		Let $C=\sqrt{(\sigma_v^2 + \sigma_v^2)/{\tilde\beta}}$.  From lemma~\ref{lemma:estimate}, we have
		\[
		\int_{\mathbb{R}^2}  (v-v_\h)^2 p_{\infty}^\h(v,w)\,dvdw \leq C^2
		\]
		and hence, since by Cauchy-Schwarz $\left| \int_{\mathbb{R}^2}  (v-v_\h) p_\infty^\h\,dx \right| \leq \left( \int_{\mathbb{R}^2}  (v-v_\h)^2 p_{\infty}^\h\,dx \right)^{1/2}$, we find that
		\[
		v_\h - C \leq \int_{\mathbb{R}^2}  x_1 p_{\infty}^\h(x)\,dx  \leq v_\h + C,
		\]
		\ie, according to the proof of lemma~\ref{lemma:estimate},
		\[
		\barv(p^\h_\infty) \underset{|\alpha |\to  \infty}{\sim}\left(J\alpha\right)^{\frac13}.
		\]
		It follows that $\barv(p^\h_\infty) - \alpha$ goes to $\pm \infty$ when $\alpha$ goes to $\mp \infty$. By corollary~\ref{cor:vcont}, the function $\h \mapsto 
		\barv(p^\h_\infty)$ is continuous, and therefore $\barv(p^\h_\infty)-\alpha$ takes the value 0 at least once, 
		which implies the existence of an invariant distribution, denoted $p_\infty$, for \eqref{eq:mf-elecMeMo}. The corresponding value of the parameter $\h$ is $\barv(p_\infty)$.
\end{proof}
\begin{remark}\label{rem:nonuniqueness}
As opposed to proposition~\ref{prop:invdistrib}, theorem~\ref{theo:invvlasovelec} does not guarantee uniqueness of the stationary measure.
\end{remark}
 \section{Existence of a centre manifold}\label{section:centermanifold}
 In this section, we fix the parameters at a given value $\params$.
 We consider a stationary measure $\mu_\infty^{\params} = p_\infty^{\params} dx$ of the MeMo equations. If $\mathbf F_{\barv(p_\infty^{\params})}^{\params}$ denotes the corresponding nonlinear Fokker--Planck operator, we have $\mathbf F_{\barv(p_\infty)}^{\params} p_\infty^{\params}=0$, \ie $p_\infty^{\params}$ is a stationary solution of the equation $\dot{p} =  \mathbf F_{\barv(p_\infty^{\params})}^{\params} p$. Our next goal is to investigate whether this solution can \emph{bifurcate} as some of the parameters appearing in the MeMo equations vary. One way to do this is to prove that there exists a local finite-dimensional centre manifold near $p_\infty$, using the theorems in \cite{haragus_local_2010}. The strategy is to write $\mathbf F_{\barv(p)} p$ in canonical form in a neighbourhood of $p_\infty^{\params}$ and to verify that it satisfies the hypotheses in \cite{haragus_local_2010}, see below. To do this, we make extensive use of the theory of $C_0$-semigroups \cite{pazy_semigroups_2010,engel_one-parameter_2006}.

 \subsection{The nonlinear Fokker--Planck equation centred at \texorpdfstring{$p_\infty^{\params}$}{p∞(θ)}} 
 We write a solution to \eqref{eq:nlFP} as $p = p_\infty^{\params} + q$, where $q$ is such that
 \[
 p_\infty^{\params} + q \geq 0  \text{ \rm and }  q \in \ker \int_{\mathbb R^2},
 \]
 so that $p$ is a probability density. The quadratic nonlinearity gives
 \[
 \mathbf{F}^{\params}_{\barv(p_\infty^{\params}+q)}(p_\infty^{\params}+q) = \mathbf{F}^{\params}_{\barv(p_\infty^{\params})}p_\infty^{\params} + \mathbf{F}^{\params}_{\barv(p_\infty^{\params})}q {+} J  
 \barv(q) \partial_v p_\infty ^{\params}
 {+} J  
 \barv(q)\partial_v q.
 \]
 Because $\mathbf{F}^{\params}_{\barv(p_\infty^{\params})} p_\infty^{\params} =0$, it follows that:
 \[
 \mathbf{F}^{\params}_{\barv(p_\infty^{\params}+q)} (p_\infty^{\params}+q) = \mathbf F^{\params}_{\barv(p_\infty^{\params})} q + \mathbf B ^{\params}q+ \mathbf Q^{\params}(q),
 \]
 where the linear operator $\mathbf{B}^{\params}$ is given by
 \begin{equation}\label{eq:Be}
 	\mathbf B^{\params} q \defe  J \barv(q)\partial_v  p_\infty^{\params},
 \end{equation}
 and the nonlinear operator $\mathbf Q^{\params}$ is given by
 \begin{equation}\label{eq:Re}
 	\mathbf Q^{\params}(q) \defe J\barv(q)\partial_v  q.
 \end{equation}
 The problem we consider is to investigate the solutions to
 \begin{equation*}\label{eq:locale}\tag{local NLFP}
 		\dot{q} =  \mF^{\params}_{\barv(p_\infty^{\params}+q)} (p_\infty^{\params}+q) = \mF_{\barv(p_\infty^{\params})}^{\params} q + \mathbf{B}^{\params} q + \mathbf{Q}^{\params}(q).
 \end{equation*}
 It is useful to introduce
 \begin{equation}\label{eq:Ltheta}
 	\mathbf L^{\params}\defe \mF_{\barv(p_\infty^{\params})}^{\params} + \mathbf{B}^{\params}.
\end{equation} 
When the context is clear, we drop the dependence on the parameter $\params$.
 \subsection{Study of the adjoint Fokker--Planck operator \texorpdfstring{$\mathbf F_{\barv(p_\infty)}^*$}{F\_barv(p\_infinity)}}\label{subsec:adjoints}

We found it easier to study problem \eqref{eq:locale} by first studying the (formal) adjoint operator $\mathbf F_{\barv(p_\infty)}^*$.
According to \eqref{eq:lhs} and \eqref{eq:G1h}  the adjoint operator $\mathbf F_{\barv(p_\infty)}^*$ of $\mathbf F_{\barv(p_\infty)}$ is given by
\[
\mathbf F_{\barv(p_\infty)}^* \varphi = 
\frac{\sigma_v^2}{2}\partial_v^2\varphi +
\frac{\sigma_w^2}{2}\partial_w^2 \varphi  
+ G_1^{\barv(p_\infty)}\partial_v \varphi + G_2 \partial_w \varphi 
\]
 for all $\varphi\in C^2_c(\mathbb R^2)$.
We establish the following result.

In this section, we write 
\[
\mathbf F_\infty^*\defe \mathbf F_{\barv(p_\infty)}^*.
\]
\begin{theorem}\label{theo:metafune}
Grant hypothesis~\ref{hyp:isolatedneuron}. Define
\begin{equation}\label{eq:Phi}
	\Phi := -\int G_1^{\barv(p_\infty)}(v,w) \,d v + \frac{a}{2}  w^2.
\end{equation}
The operator $\mathbf F_\infty^*$ with domain $H^{2}(e^{-\Phi})$ generates a positive, analytic, compact $C_0$-semigroup on $L^2(e^{-\Phi})$, denoted $(\mathbf T^*_\infty(t))_{t\geq 0}$.
Its restriction to $C_b(\mathbb R^2)$ is the Markov semigroup with weak infinitesimal generator $\mathbf{  F}_\infty^*$.
\end{theorem}
\begin{proof}
In order to apply the results of Metafune \textit{et al.} \cite{metafune_lp-regularity_2005}, we introduce the new variables $\tilde v = v \sigma_v /\sqrt{2} $ and $\tilde w =w \sigma_w /\sqrt{2} $, \ie consider the mapping $\mathbf U: C_c^{\infty}\left(\mathbb R^2 \right) \to C_c^{\infty}\left(\mathbb R^2 \right)$ such that $\mathbf U \varphi = \tilde \varphi$ defined by
\[
(\mathbf U \varphi)(\tilde v, \tilde w) \defe \tilde \varphi (\tilde v, \tilde w) = \varphi(v,w).
\]
This gives rise to the operator $\mathbf{ \tilde{F}}_\infty^* = \mathbf U \mathbf F_\infty \mathbf U^{-1}$ given by
\begin{equation*}
\mathbf{ \tilde{F}}_\infty^* \tilde \varphi = \tilde \Delta \tilde \varphi 
  + \tilde{G}_1^{\barv(p_\infty)}\partial_{\tilde v} \tilde \varphi + \tilde{G}_2 \partial_{\tilde w} \tilde \varphi,
\end{equation*}
where  $ \tilde G_1^{\barv(p_\infty)}(\tilde v, \tilde w) = \frac{\sqrt{2}}{\sigma_v} G_1^{\barv(p_\infty)}(\tilde v \frac{\sqrt{2}}{\sigma_v}, \tilde w \frac{\sqrt{2}}{\sigma_w})$,  $ \tilde G_2(\tilde v, \tilde w) = \frac{\sqrt{2}}{\sigma_w}G_2(\tilde v \frac{\sqrt{2}}{\sigma_v}, \tilde w \frac{\sqrt{2}}{\sigma_w})$, and $\tilde \Delta = \partial_{\tilde v^2} + \partial_{\tilde w^2} $.

Let us write  the vector field $(\tilde G_1^{\barv(p_\infty)}, \tilde G_2)$ as the sum $-\tilde \nabla \tilde \Phi + \tilde H$, where the function $\tilde \Phi$ is given by
\[
\tilde \Phi \defe -\int \tilde G_1^{\barv(p_\infty)}(\tilde v,\tilde w)  \,d\tilde v + \frac{a}{\sigma_w^2}  \tilde w^2,
\]
and
\[
\tilde H \defe  \begin{pmatrix}
	0  \\
 	\frac{2}{\sigma_v \sigma_w} (1+b) \tilde v
	\end{pmatrix}
\]
satisfies $ \widetilde{\text{\rm div }}\tilde H =0$.
With these notations, we can rewrite the expression for $\mathbf{\tilde  F}_\infty^*$ as
\[
\mathbf{\tilde F}_\infty^* \tilde \varphi = \tilde \Delta \tilde \varphi  - \tilde \nabla \tilde \Phi \cdot \tilde \nabla \tilde \varphi  + \tilde H \cdot \tilde \nabla \tilde \varphi.
\]
Note that $\tilde \Phi :  \mathbb{R}^2 \to \mathbb{R}$ is the sum of a degree-4 polynomial in $\tilde v$ with a positive leading coefficient $\frac{1}{\sigma_v^4}$ and a degree-2 polynomial in $\tilde w$ equal to $\frac{a}{\sigma_w^2} \tilde w^2 + \frac{2}{\sigma_v \sigma_w} \tilde v \tilde w$. Since $a > 0$, we can eliminate the cross term using Young's inequality:
\[
\left| \frac{2}{\sigma_v \sigma_w} \tilde v \tilde w \right| \leq \frac{a}{2 \sigma_w^2} \tilde w^2 + \frac{2 }{a \sigma_v^2} \tilde v^2,
\]
so that
\[
\frac{a}{\sigma_w^2} \tilde w^2 + \frac{2}{\sigma_v \sigma_w} \tilde v \tilde w \geq \frac{a}{2 \sigma_w^2} \tilde w^2 - \frac{2}{a \sigma_v^2} \tilde v^2.
\]
$\tilde \Phi$ is therefore bounded below by the sum of a degree-4 polynomial in $\tilde v$ with a positive leading coefficient and the monomial $\frac{a}{2 \sigma_w^2} \tilde w^2$, implying
\[
\tilde \Phi(\tilde v, \tilde w) \geq c_1 \tilde v^4 + c_2 \tilde w^2 + c_3,
\]
for some constants $c_i$, $i=1,2,3$ with $c_1,c_2 > 0$ and therefore
\[
\int_{\mathbb{R}^2} e^{-\tilde \Phi} d\tilde x< \infty.
\] 
We consider the operator $\mathbf{\tilde  F}_\infty^*$ on $L^2(e^{-\tilde \Phi})$. 
We make use of  the following theorem.
\begin{theoremstar}[Metafune et al., 2015]\label{theo:metafunenormalized}
Grant assumption~\ref{hyp:isolatedneuron}.
The operator $\mathbf{\tilde  F}_\infty^*$ with domain $H^{2}(e^{-\tilde \Phi})$ generates a positive, analytic, compact $C_0$-semigroup on $L^2(e^{-\tilde \Phi})$, denoted $(\mathbf{\tilde T}^*_\infty(t))_{t\geq 0}$.
\end{theoremstar}
\begin{proof}
This is a consequence of \cite{metafune_lp-regularity_2005}[theorem 7.4]. 
In order to apply this theorem, it is sufficient to check that the following conditions are satisfied (see also \cite{metafune_lp-regularity_2005}[remark 7.5]) :
\begin{enumerate}
	\item \label{itm:1}
	because $\widetilde{\text{\rm div}} \tilde H = 0$:
	\[
	\forall \varepsilon  > 0 \ \exists c_\varepsilon > 0, \|\tilde D^2 \tilde \Phi \|_{op} \leq \varepsilon \| \tilde \nabla \tilde \Phi \|^2 + c_\varepsilon,
	\]
	where $\|\tilde D^2 \tilde \Phi \|_{op}$ is  the  operator norm of the Hessian of $\tilde \Phi$ induced by the Euclidean norm,
	\item \label{itm:2}
	\[
	\exists d \in (0, 1/2) \text{ and } \hat{c} > 0, \|\tilde H\| \leq d \| \tilde \nabla \tilde \Phi \| + \hat{c}.
	\]
\end{enumerate}

A simple computation shows that
\[
\tilde D^2 \tilde \Phi = \begin{bmatrix}
	A(\tilde v) & \frac{2 }{\sigma_v \sigma_w} \\
	\frac{2 }{\sigma_v \sigma_w} & \frac{2a}{\sigma_w^2}
\end{bmatrix},
\quad 
A(\tilde v) \defe \frac{12}{\sigma_v^4} \tilde v^2 - \frac{4 \sqrt{2}}{\sigma_v^3} \tilde v + \frac{2(\lambda - J)}{\sigma_v^2}.
\]
We use the fact that the operator norm $\|\,\|_{op}$ is bounded above by the Frobenius norm $\|\,\|_{F}$. We have
\[
\|\tilde D^2 \tilde \Phi \|_{F} = \sqrt{A(\tilde v)^2 + c},
\]
where $c$ is the positive constant $\frac{4}{\sigma_w^2}(\frac{2}{\sigma_v^2} + \frac{a^2}{\sigma_w^2})$. It follows that there exists a positive constant $C$ such that
\[
\|\tilde D^2 \tilde \Phi \|_{F}  \leq C (1 + \tilde v^2),
\]
and therefore
\[
\|\tilde D^2 \tilde \Phi \|_{op}  \leq C (1 + \tilde v^2).
\]
It suffices to show that
\[
1 + \tilde v^2 \leq \varepsilon \| \tilde \nabla \tilde \Phi \|^2 + c_\varepsilon.
\]
\begin{lemmastar}
There exists $C > 0$ such that, for $| \tilde v |$ sufficiently large,
\[
\| \tilde \nabla \tilde \Phi \| \geq C | \tilde v |^3,
\]
uniformly in $\tilde w$.
\end{lemmastar}
\begin{proof}
We compute
\[
\partial_{\tilde v}\tilde \Phi= \tilde P(\tilde v) + \frac{2}{\sigma_v \sigma_w} \tilde w,
\]
where $\tilde P$ is a polynomial of degree 3 in $\tilde v$, and
\[
\partial_{\tilde w}\tilde \Phi= \frac{2}{\sigma_v \sigma_w} \tilde v + \frac{2a}{\sigma_w^2} \tilde w.
\]
The trick is to eliminate $\tilde w$ by considering the linear combination
\[
a\frac{\sigma_v}{\sigma_w} \partial_{\tilde v}\tilde \Phi -  \partial_{\tilde w}\tilde \Phi = a\frac{\sigma_v}{\sigma_w} \tilde P(\tilde v) - \frac{2 }{\sigma_v \sigma_w} \tilde v \defe \tilde Q(\tilde v).
\]
Since the coefficient of $\tilde v^3$ in $\tilde P(\tilde v)$ and hence in $\tilde Q(\tilde v)$ is positive, there exist $R, C > 0$ such that 
\[
| \tilde Q(\tilde v) | > C | \tilde v |^3, \quad | \tilde v | \geq R.
\]
By Cauchy-Schwarz
\[
| \tilde Q(\tilde v) |  = | a\frac{\sigma_v}{\sigma_w} \tilde \Phi_{\tilde v} -  \tilde \Phi_{\tilde w} | \leq \sqrt{a^2 \left( \frac{\sigma_v}{\sigma_w} \right)^2 + 1} \ \| \tilde \nabla \tilde \Phi \|
\]
which implies that
\[
\| \tilde \nabla \tilde \Phi \| \geq C | \tilde v |^3 \quad | \tilde v | \geq R,
\]
uniformly in $\tilde w$.
\end{proof}
By the previous lemma, we have
\[
 \| \tilde \nabla \tilde \Phi \| \geq C |\tilde v|^3
\]
for $|\tilde v|$ large, and hence
\[
\tilde v^2 \leq C \| \tilde \nabla \tilde \Phi \|^{2/3}.
\]
And since for all $\varepsilon > 0$, there exists $C_\varepsilon\geq 0$ such that for all $r\geq0$: 
\[
r^{2/3} \leq \varepsilon r + C_\varepsilon,
\]
we have
\[
\|\tilde D^2 \tilde \Phi \|_{op} \leq \varepsilon \| \tilde \nabla \tilde \Phi \| + c_\varepsilon.
\]
This is true for $|\tilde v|$ sufficiently large, say $|\tilde v| \geq R$, uniformly in $\tilde w$. For $|\tilde v| < R$, let $M_R$ be the maximum of  $\sqrt{A(\tilde v)^2 + c}$; then we have
\[
\|\tilde D^2 \tilde \Phi \|_{op}  \leq \|\tilde D^2 \tilde \Phi \|_{F} \leq \varepsilon \| \tilde \nabla \tilde \Phi \| + M_R\quad |\tilde v | < R
\]
for all $\varepsilon > 0$.

\noindent
{\bf Verification of (2).}
We have
\[
\| \tilde H (\tilde v) \| = \frac{2}{\sigma_v \sigma_w} | 1+b | \ | \tilde v |,
\]
and therefore, by the previous lemma,
\[
\frac{\| \tilde H (\tilde v) \| }{\| \tilde \nabla \tilde \Phi(\tilde v, \tilde w) \| } \leq \frac{c}{\tilde v^2} \to 0 \text{ as } \| (\tilde v, \tilde w) \| \to \infty.
\]
\begin{lemmastar}\label{lem:ratio}
Let $f,\,g : \mathbb{R}^2 \to \mathbb R^+$ be two nonnegative continuous functions such that $f=o(g)$. For all $d > 0$ there exists $c_d > 0$
\[
f \leq d g + c_d.
\]
\end{lemmastar}
\begin{proof}
Let us choose $d > 0$. There exists $R > 0$ such that  ${f(x)}\leq |f(x)| \leq d {g(x)}$ for $\| x \| \geq R$, since $g(x) \geq 0$. This proves the lemma for $\| x \| \geq R$. 
Since $f -d g$ is continuous, it is bounded in the ball of radius $R$ by $M^R$. The proof is completed by taking $c_d \defe \max (1, M^R)$.
\end{proof}
According to this lemma, we can write that for all $d > 0$ there exists $c_d > 0$ such that
\[
\| \tilde H (\tilde v) \|  \leq d \| \tilde \nabla \tilde \Phi (\tilde v, \tilde w)\|  + c_d
\]
for all $| \tilde v | \geq R$, uniformly in $\tilde w$.
For $| \tilde v | < R$, we have $\|  \tilde H (\tilde v) \| < \frac{2}{\sigma_v \sigma_w} | 1+b | \  R$, so that
\[
\| \tilde H (\tilde v) \|  \leq d \| \tilde \nabla \tilde \Phi (\tilde v, \tilde w\|  + c_d
\]
for all $d>0$, with $c_d = \frac{2}{\sigma_v \sigma_w} | 1+b | \  R$.
\end{proof}
We now finish the proof of theorem~\ref{theo:metafune}.
The first part of the theorem follows by noting that $\Phi(v,w) = \tilde \Phi(\tilde v, \tilde w)$ and remembering that $\mathbf{ \tilde{F}}_\infty^* = \mathbf U \mathbf F_\infty \mathbf U^{-1}$.

We now deal with the last part. Being analytic, $\mathbf T^*_\infty(t)p_0\in D(\mF_\infty^*)$ for $t>0$ and $p_0\in C_b(\mathbb R^2)$, hence $x\to(\mathbf T^*_\infty(t)p_0)(x)$ is continuous on $\mathbb R^2$ because the weight $e^{-\Phi}$ does not vanish (which implies that $\mathbf T^*_\infty(t)p_0$ belongs to $H^1_{loc}(\mathbb{R}^2)$).
As $\mT^*_\infty(t)$ is a positive operator, we then find that $\norm{\mT^*_\infty(t)}_{\mathcal L(C_b(\mathbb R^2))}\leq 1$. Hence, the restriction of the semigroup $\mT^*_\infty$ to $C_b(\mathbb R^2)$ defines a semigroup on $C_b(\mathbb R^2)$ (which is not necessarily strongly continuous). By definition, it is a solution of the PDE $\dot u = \mathbf F^*_\infty u$. \cite[theorem 4.1.10]{lorenzi_analytical_2006} gives uniqueness for this PDE and thus shows that $(\mT^*_\infty(t))$ is the Markov semigroup.
\end{proof}

\begin{remark}\label{rem:changevar}
Note that all the inequalities that we use from \cite{metafune_lp-regularity_2005}, which are valid in the $(\tilde v, \tilde w)$ variables, remain valid in the $(v,w)$ variables.
\end{remark}
\subsection{Identification of the adjoint of \texorpdfstring{$\mF_\infty^*$ in $L^2(e^{-\Phi})$}{F\_infinity and L2(e\^-Phi)}}

The spaces $L^2(e^{\pm\Phi})$ are in one-to-one correspondence via multiplication by the function $e^\Phi$, as shown in the next lemma.
\begin{lemma}\label{lem:isometry}
The bijective map $\mathbf S:\varphi \to e^\Phi \varphi$ is an isometry from $L^2(e^\Phi)$ to $ L^2(e^{-\Phi})$.
\end{lemma}
\begin{proof}
We have
for all $\varphi \in L^2(e^\Phi)$
\[
\| \varphi \|_{L^2(e^\Phi)}^2 = \int_{\mathbb{R}^2}  \varphi^2 e^\Phi \,dx = \int_{\mathbb{R}^2}  (e^\Phi \varphi)^2 e^{-\Phi} \,dx  = \| e^\Phi \varphi  \|_{L^2(e^{-\Phi})}^2= \| \mathbf S \varphi  \|_{L^2(e^{-\Phi})}^2.
\]
\end{proof}
We next present the following theorem, which is central to our analysis.
\begin{theorem}\label{theo:Astarsemi}
Let $\mF_\infty^\dagger$ be the adjoint of the generator $\mF_\infty^*$ in $L^2(e^{-\Phi})$, and $ \mT^\dagger_\infty$ the corresponding semigroup. The operator 
\[\mathbb F_\infty \defe \mathbf{S}^{-1} \mF_\infty^\dagger \, \mathbf{S}\] 
with domain 
\[
D(\mathbb F_\infty) = \mathbf{S}^{-1} H^2(e^{-\Phi})
\]
generates a positive analytic  compact $C_0$-semigroup in $L^2(e^{\Phi})$, denoted $(\mathbb T_\infty(t))_{t\geq 0}$.

Additionally:
\begin{enumerate}
	\item When restricted to probability densities, this semigroup is the one corresponding to the Fokker--Planck equation \eqref{eq:dtmu} with $\h=\barv(p_\infty)$.
	\item  For all $\varphi\in C^2_c(\mathbb R^2)$, $\mathbb F_\infty \varphi = \mF_{\barv(p_\infty)}\varphi$.
\end{enumerate}
With a slight abuse of notation, we write $\mF_\infty$ (resp. $\mT_\infty$) for $\mathbb F_\infty$ (resp. $\mathbb T_\infty$).
\end{theorem}

\begin{proof}
$L^2(e^{-\Phi})$ and $H^2(e^{-\Phi})$ are Hilbert spaces. Hence, according to theorem~\ref{theo:metafune}, the operator ${\mF}_\infty^\dagger$ generates a positive analytic compact $C_0$-semigroup on $L^2(e^{-\Phi})$ with domain $H^2(e^{-\Phi})$.  The first part of the theorem follows from the fact that the operators $\mathbb F_\infty$ and ${\mathbf {F}}_\infty^\dagger$ are conjugate.

To prove part (1) of the theorem, we need the following lemma. 

\begin{lemmastar}
For all $p_0\in L^2(e^\Phi)$ and $\varphi\in C_b(\mathbb R^2)$:
\begin{equation}\label{eq:Ep0}
\langle \varphi, \mathbb T_\infty (t) p_0 \rangle = \langle \mathbf T^*_\infty(t)  \varphi, p_0 \rangle.
\end{equation}
When $p_0$ is a probability density, this is $\mathbb{E}_{p_0} [\varphi(X_t) ]$ where $(X_t)_{t \geq 0}$ is the solution to \eqref{eq:EC} with $\alpha=\barv(p_\infty)$.
\end{lemmastar}

\begin{proof}
	By Cauchy-Schwarz, $\int_{\mathbb R^2} |p_0| = \int_{\mathbb R^2} |p_0 e^{\Phi/2} | e^{-\Phi/2} <\infty$ so that the following is finite: 
	\begin{align*}
		\langle \varphi,  \mathbb T_\infty(t) p_0 \rangle & 
		:=  \int_{\mathbb{R}^2} \varphi(x) \left(\mathbf{S}^{-1}  \mT_\infty^\dagger(t) \mathbf{S} p_0  \right)(x)\,dx\\
		& =  \int_{\mathbb{R}^2} \varphi(x) \left( \mT_\infty^\dagger(t)   \mathbf{S} p_0  \right)(x) e^{-\Phi(x)}\,dx \\
		& = \langle \varphi, \mT_\infty^\dagger(t) \mathbf{S} p_0   \rangle_{L^2(e^{-\Phi})}\\
		&= \langle \mT^*_\infty(t)  \varphi, \mathbf{S} p_0   \rangle_{L^2(e^{-\Phi})}\\
		& = \langle \mT^*_\infty(t)  \varphi, p_0 \rangle.
	\end{align*}
	To pass from the third line to the fourth, we use the property of the adjoint in $L^2(e^{-\Phi})$.
By theorem~\ref{theo:metafune} $(\mT^*_\infty(t)  \varphi)(x)=\mathbb E[\varphi(X_t)|X_0=x]$ where $(X_t)$ is the solution of \eqref{eq:EC} with $\alpha=\barv(p_\infty)$ for $\varphi\in C_b(\mathbb R^2)\subset L^2(e^{-\Phi})$. Hence 
\[
\langle \varphi, \mathbb T_\infty(t) p_0 \rangle_{L^2(\mathbb{R}^2)} = \mathbb{E}_{p_0} [\varphi(X_t)  ]
\]
when $p_0$ is a probability density such that $\int_{\mathbb R^2} v^2 p_0(x)dx<\infty $ (see proposition~\ref{prop:EC}).
\end{proof}
We now prove the last part of the theorem. For $\varphi \in C_c(\mathbb R^2)$, differentiating \eqref{eq:Ep0} with respect to  $t$, we obtain $\langle \varphi,  \mathbb F_\infty p_0 \rangle=\langle \mF^*_\infty  \varphi, p_0 \rangle=\langle \varphi, \mF_\infty p_0 \rangle$. This completes the proof of the theorem.
\end{proof}
\begin{remark} \label{rem:Hnorm} The set $\mathbf{S}^{-1} H^2(e^{-\Phi})$ defined in theorem~\ref{theo:Astarsemi} has a natural Hilbert space structure, with inner product inherited from that of $H^2(e^{-\Phi})$ via $\mathbf S$: for all $q \in \mathbf{S}^{-1} H^2(e^{-\Phi})$ we have $e^\Phi q \in H^2(e^{-\Phi})$, and the inner product on $\mathbf{S}^{-1} H^2(e^{-\Phi})$ is defined by
\[
\langle q_1,\,q_2\rangle_{\mathbf{S}^{-1} H^2(e^{-\Phi})} \defe \langle e^\Phi q_1,\,e^\Phi q_2 \rangle_{H^2(e^{-\Phi})}\quad \forall q_1,\,q_2 \in \mathbf{S}^{-1} H^2(e^{-\Phi}).
\]
\end{remark}
\begin{remark}\label{rem:inv1}
$(\mT_\infty(t))_{t\geq 0}$ leaves invariant $\mathbf{S}^{-1} H^2(e^{-\Phi}) \cap \ker\int_{\mathbb R^2}$. Indeed, taking $\varphi=\mathbf 1\in L^2(e^{-\Phi})$,  we obtain $(\mT^*_\infty(t)\mathbf{1})(x)=\mathbb E[\varphi(X_t)|X_0=x]=\mathbf{1}$ and therefore
\[
\int_{\mathbb R^2} \mathbf T_\infty(t) q_0(x)\,dx = \langle \mathbf 1,  \mT_\infty(t) q_0 \rangle  = \langle \mT^*_\infty(t)  \mathbf 1, q_0 \rangle =\langle \mathbf 1,  q_0 \rangle = \int_{\mathbb R^2} q_0(x) \,dx = 0
\]
for all $q_0 \in \mathbf{S}^{-1} H^2(e^{-\Phi}) \cap \ker\int_{\mathbb R^2}$.
\end{remark}
Since $\ker\int_{\mathbb R^2}$ defines a closed subspace of $\mathbf{S}^{-1} H^2(e^{-\Phi})$, by \cite{engel_one-parameter_2006}[I.5.12 or II.2.3], we can restate theorem~\ref{theo:Astarsemi} as:
\begin{corollary}\label{theo:Astarsemi1}
The operator $\mathbf F_\infty$  defined in theorem~\ref{theo:Astarsemi} with domain $\mathbf{S}^{-1} H^2(e^{-\Phi})  \cap \ker\int_{\mathbb R^2}$ generates an analytic  compact $C_0$-semigroup in $L^2(e^{\Phi})\cap \ker \int_{\mathbb R^2}$, also denoted $(\mathbf T_\infty(t))_{t\geq 0}$. This semigroup is the restriction to $L^2(e^{\Phi})\cap \ker\int_{\mathbb R^2}$ of the one in theorem~\ref{theo:Astarsemi}.
\end{corollary}
\subsection{Properties of the domain of \texorpdfstring{$\mathbb F_\infty$}{mathbb F\_infinity}.}
We next establish regularity properties of the stationary densities of the nonlinear Fokker--Planck equation, that is, of the elements of $D(\mathbb F_\infty)$.
We have the following corollary.
\begin{corollary}\label{cor:pinftyinH2}
The stationary density $p_\infty$ belongs to $D(\mathbb F_\infty^n)$ for all $n> 0$. In particular it belongs to $C^\infty(\mathbb R^2)$.
\end{corollary}
\begin{proof}
$0$ is an eigenvalue of $\mF_\infty^\dagger$ because $\mF_\infty^*\mathbf 1=0$ and thus $1$ is an eigenvalue of $\mT_\infty^\dagger(t)$ for all $t > 0$. The same holds by conjugacy for $\mathbb T_\infty(t)$ and $\mathbb F_\infty$. Let us denote by $\bar p_\infty\in D(\mathbb F_\infty)$ the corresponding eigenvector of $\mathbb F_\infty$.  
By \eqref{eq:Ep0}, $\bar p_\infty$ is an invariant distribution of $\mathbf T^*_\infty$ which is the Markov semigroup when restricted to $C_b(\mathbb R^2)$: 
\[
\forall\phi\in C_b(\mathbb R^2),\quad \langle \mathbb T_\infty(t)\phi, \bar p_\infty \rangle = \langle \mathbf \phi, \bar p_\infty \rangle = \mathbb E_{\bar p_\infty}(\phi(X_t)).
\]
It is thus an invariant distribution of the SDE \eqref{eq:EC}.
By uniqueness in proposition~\ref{prop:invdistrib}, we conclude that $\bar p_\infty= p_\infty$. This implies that $p_\infty\in D(\mathbb F_\infty^n)$ for all $n> 0$.

On every compact $K\subset\mathbb R^2$,
\[
0<\inf_K e^{-\Phi}
\le \sup_K e^{-\Phi}<\infty,
\]
because $\Phi$ is a smooth polynomial. Therefore
\[
 H^2(e^{-\Phi})
\subset H^2_{\rm loc}(\mathbb R^2).
\]
Therefore from $p_\infty \in D(\mbF_\infty)$ and
$
D(\mbF_\infty)=\mS^{-1}H^2(e^{-\Phi})$ where
$\mS=e^\Phi$,
we obtain
$
\mS p_\infty=e^\Phi p_\infty \in H^2_{\rm loc}(\mathbb R^2).
$
Since multiplication by $e^{-\Phi}$ preserves $H^2_{\rm loc}(\mathbb R^2)$ because $e^{-\Phi} \in C^\infty$, we have
\[
p_\infty = e^{-\Phi}(\mS p_\infty) \in H^2_{\rm loc}(\mathbb R^2).
\]
Thus
\[
D(\mbF_\infty) \subset H^2_{\rm loc}(\mathbb R^2),
\]
and, in particular 
\[
p_\infty\in H^1_{\mathrm{loc}}(\mathbb R^2).
\]
Moreover $\mbF_\infty p_\infty = 0$. 
The operator $\mbF_\infty$ is uniformly elliptic with $C^\infty$ coefficients. Therefore, by the higher interior regularity theorem for elliptic equations \cite{evans_partial_2022}[§6.3.1, theorem 2], applied on an arbitrary bounded set $U\Subset\mathbb R^2$, we obtain
\rem{weak solution donc pas de bc!}
\[
p_\infty\in H^{m+2}_{\mathrm{loc}}(U)
\]
for every $m\ge0$, since $0\in H^m(U)$ for every $m$. Since $U\Subset\mathbb R^2$ is arbitrary,
\[
p_\infty\in H^{2n}_{\mathrm{\rm loc}}(\mathbb R^2),\ n\ge1.
\]
Local Sobolev embedding then yields $p_\infty\in C^\infty(\mathbb R^2)$.
This concludes the proof.
\end{proof}

\begin{remark}\label{rem:pinfinity}
Note that this implies that $p_\infty \in L^2(e^\Phi)$ since $p_\infty \in D(\mathbf F_\infty)$ implies $e^\Phi p_\infty \in H^2(e^{-\Phi})$ and hence $\int_{\mathbb{R}^2}  (p_\infty)^2 e^\Phi\,dx = \int_{\mathbb{R}^2}  (e^\Phi p_\infty)^2e^{-\Phi}\,dx < \infty$.
\end{remark}
We next prove that the two linear maps $\mathbf{S}^{-1} H^2(e^{-\Phi}) \to L^2(e^\Phi)$, given by $q \mapsto \partial_v q$ and $q \mapsto v\partial_v q$, are continuous.
\begin{lemma}\label{lem:partialvcont}
The linear map $q  \mapsto \partial_v q$ is continuous from $\mathbf{S}^{-1} H^2(e^{-\Phi}) $ to $L^2(e^\Phi)$.
\end{lemma}
\begin{proof}
We first claim that $C^\infty_c(\mathbb R^2)$ is dense in $\mathbf{S}^{-1} H^2(e^{-\Phi})$. Indeed, according to lemma~\ref{lem:isometry} $\mathbf{S}^{-1} H^2(e^{-\Phi}) \subset L^2(e^\Phi)$ and $L^2(e^\Phi) \subset L^2(\mathbb R^2)$. Our claim follows from the fact that $C^\infty_c(\mathbb R^2)$ is dense in $L^2(\mathbb R^2)$.

We therefore assume that $q\in C^\infty_c(\mathbb R^2)$ so that $\partial_v q\in L^2(e^\Phi)$.

We shall prove that $\| \partial_v q \|^2_{L^2(e^\Phi)} \leq C \| q \|^2_{\mathbf{S}^{-1} H^2(e^{-\Phi})}$ for $C$ independent of $q$. If $q \in  \mathbf{S}^{-1} H^2(e^{-\Phi})$ then $q = r e^{-\Phi}$ for some $r \in H^2(e^{-\Phi})$ and by definition
$\| q \|^2_{\mathbf{S}^{-1} H^2(e^{-\Phi})}= \| r \|^2_{H^2(e^{-\Phi})}$ (remark~\ref{rem:Hnorm}).
It follows that
\begin{multline}\label{eq:partialvcont}
\| \partial_v q \|^2_{L^2(e^\Phi)} = \int_{\mathbb{R}^2}  (\partial_v q)^2 e^\Phi = \int_{\mathbb{R}^2}  (- r \partial_v \Phi + \partial_v r)^2 e^{-\Phi} = \\
\int_{\mathbb{R}^2}  r^2 (\partial_v \Phi)^2 e^{-\Phi} + \int_{\mathbb{R}^2}  (\partial_v r)^2 e^{-\Phi} - 2 \int_{\mathbb{R}^2}  (\partial_v \Phi) r \partial_v r e^{-\Phi} \, dx.
\end{multline}
Consider the first integral on the right-hand side of \eqref{eq:partialvcont}. We have
\[
\int_{\mathbb{R}^2}  r^2 (\partial_v \Phi)^2 e^{-\Phi} \leq \int_{\mathbb{R}^2}  \| \nabla \Phi \|_2^2 r^2  e^{-\Phi} \, dx  = \|\ r\|\nabla \Phi \|_2 \ \|_{L^2(e^{-\Phi})}^2,
\]
and, according to \cite{metafune_lp-regularity_2005}[lemma 7.1], $\|\ r\|\nabla \Phi \|_2 \ \|_{L^2(e^{-\Phi})}^2 \leq C\| r \|_{H^1(e^{-\Phi})}^2$ for some positive constant $C$ (see remark~\ref{rem:changevar}). Since $\| r \|_{H^1(e^{-\Phi})}^2 \leq \| r \|_{H^2(e^{-\Phi})}^2$ we conclude that
\begin{equation}\label{eq:partialvcont2}
\int_{\mathbb{R}^2}  r^2 (\partial_v \Phi)^2 e^{-\Phi} \leq C \| r \|_{H^2(e^{-\Phi})}^2.
\end{equation}
Consider the second integral on the right-hand side of \eqref{eq:partialvcont}. We immediately obtain
\[
\int_{\mathbb{R}^2}  (\partial_v r)^2 e^{-\Phi} \leq \| r \|_{H^2(e^{-\Phi})}^2.
\]
Finally, consider the third integral on the right-hand side of \eqref{eq:partialvcont}. By integration by parts, we have
\begin{equation}\label{eq:partialvcont1}
2 \int_{\mathbb{R}^2}  (\partial_v \Phi) r \partial_v r e^{-\Phi} = \int_{\mathbb{R}^2}  r^2 (\partial_v \Phi)^2 e^{-\Phi} - \int_{\mathbb{R}^2}  r^2 \partial_{vv}^2 \Phi e^{-\Phi}.
\end{equation}
The first integral on the right-hand side was handled above; see \eqref{eq:partialvcont2}. As for the second, we use again the inequality
\[
| D^2\Phi | \leq \varepsilon \| \nabla \Phi \|^2 + c_\varepsilon, 
\]
from which it follows that
\[
| \partial_{vv}^2 \Phi | \leq | D^2\Phi | \leq \varepsilon \| \nabla \Phi \|^2 + c_\varepsilon.
\]
We can therefore bound the magnitude of the second integral on the right-hand side of \eqref{eq:partialvcont1} from above by the sum
\[
\varepsilon \int_{\mathbb{R}^2}  r^2 \| \nabla \Phi \|^2 \, e^{-\Phi} + c_\varepsilon \int_{\mathbb{R}^2}  r^2 \, e^{-\Phi}\,dx.
\]
The first integral was handled in the discussion leading to \eqref{eq:partialvcont2}, and the second is an easy consequence of Cauchy--Schwarz. By density of $C^\infty_c(\mathbb R^2)$ in $\mathbf{S}^{-1} H^2(e^{-\Phi})$, the lemma is proved.
\end{proof}

\begin{proposition}\label{prop:general}
For all $q \in \mathbf{S}^{-1} H^2(e^{-\Phi})$, we have $\partial_v q\ \in L^2(e^\Phi)$ and therefore 
$\partial_v p_\infty  \in L^2(e^\Phi)$.
\end{proposition}

\subsection{Study of the linear perturbation operator \texorpdfstring{$\mathbf{B}$}{B}.}
We consider the perturbation $\mathbf{B}$ defined by \eqref{eq:Be} of the operator ${\mathbf F}_\infty$. 
We first prove that the map $q \mapsto \barv(q)$ is continuous on $L^2(e^{\Phi})$.
\begin{lemma}\label{lem:Thetaelec}
The linear functional $\barv : L^2(e^{\Phi}) \to \mathbb{R}$ is continuous.
\end{lemma}
\begin{proof}
It suffices to write, using Cauchy-Schwarz
\[
\left| \barv(q)  \right| = \left| \int_{\mathbb{R}^2}  v q(x) \, dx \right| = \left| \int_{\mathbb{R}^2}  v e^{-\Phi/2} q(x) e^{\Phi/2}\,dx\right| \leq \left( \int_{\mathbb{R}^2}  v^2 e^{-\Phi}\,dx  \right)^{1/2} \times \| q \|_{L^2(e^{\Phi})}.
\]
The last integral is finite, since $v^2$ is integrable with respect to the measure $e^{-\Phi}dx$. The lemma is proved.
\end{proof}
We thus have the following corollary.
\begin{corollary}\label{cor:Bstarelecbounded}
The operator $\mathbf{B}$ is bounded in $L^2(e^{\Phi})\cap \ker\int_{\mathbb R^2}$.
\end{corollary}
\begin{proof}
By the definition \eqref{eq:Be} of $\mathbf B$, the continuity is a consequence of the previous lemma and proposition~\ref{prop:general}. 
$\mathbf B q$ is the product of the scalar $\barv(q)$ and the measure $\partial_v  p_\infty\,dx$, which has zero mass by integration by parts.
\end{proof}

By theorem~\ref{theo:Astarsemi}, we know that $\mF_\infty$ and $\mF_{\barv(p_\infty)}$ are the same operator on $C_c(\mathbb R^2)$. Hence:
\begin{theorem}\label{theo:totalanalytic}
The linear operator $\mF_{\barv(p_\infty)} + \mB$ with domain $\mathbf{S}^{-1} H^2(e^{-\Phi}) \cap \ker\int_{\mathbb R^2}$ generates an analytic and compact $C_0$-semigroup on $L^2(e^{\Phi}) \cap \ker\int_{\mathbb R^2}$.
\end{theorem}
\begin{proof}
Bounded additive perturbations of generators of $C_0$-semigroups preserve analyticity and compactness, as shown in \cite{pazy_semigroups_2010}[proposition~III.1.4, corollary~III.2.2].

Corollary~\ref{theo:Astarsemi1} states that ${\mF}_{\barv(p_\infty)}$ generates an analytic and compact $C_0$-semigroup ${\mT}_{\barv(p_\infty)}$ on $L^2(e^{\Phi})\cap \ker\int_{\mathbb R^2}$. Moreover, corollary~\ref{cor:Bstarelecbounded} states that the operator $\mB$ is continuous on this space, which concludes the proof.
\end{proof} 
 \subsection{Existence of a local centre manifold}\label{subsec:lcm}
The proof of the existence of a local centre manifold relies on the results in \cite[theorems 2.9 and 3.3]{haragus_local_2010}. The first step is to rewrite the equations on the Banach (in fact, Hilbert) spaces $\mathcal Z \hookrightarrow \mathcal{Y} \hookrightarrow \mathcal{X}$ (to be defined below) in the form
\begin{equation*}\label{eq:IoossForm}
	\frac{dq}{dt}= \mL q + \mR(q,\rho).
\end{equation*}
where the operators $\mathbf L$ and $\mathbf R$ satisfy
\begin{assumption}\label{hypo:HI2.1}
\ 
\begin{enumerate}
	\item $\mathbf L \in \mathcal L(\mathcal Z,\mathcal X)$
	\item for some $k \geq 2$ there exist neighbourhoods $\mathcal V_q \subset \mathcal Z$ and $\mathcal V_\rho\subset \mathbb R^7$ of $0$ such that $\mathbf R \in C^k(\mathcal V_q\times\mathcal V_\rho, \mathcal X)$,
	and
	\[
	\mathbf R(0,0) = 0, \quad D_q\mathbf R(0,0) = 0.
	\]
\end{enumerate}
\end{assumption}
The formulation simply states that $\mL$ is the linearisation of the vector field about the equilibrium $0$ at the parameter value $0\in\mathbb R^7$.
Given this, the existence of a local centre manifold is guaranteed if the following assumptions hold in addition to assumption~\ref{hypo:HI2.1}.
The first assumption is concerned with the spectrum $\Sigma$ of $\mathbf L$.
\begin{assumption}\label{hypo:HI2.4}
Consider the following decomposition of $\Sigma$
\[
\Sigma = \Sigma_+ \cup \Sigma_0 \cup \Sigma_-
\]
where
\[
\Sigma_+=\{ \lambda \in \Sigma\,;\, \text{\rm Re}\, \lambda > 0\},\ \Sigma_0=\{ \lambda \in \Sigma\,;\, \text{\rm Re}\, \lambda = 0\},\  \Sigma_-=\{ \lambda \in \Sigma\,;\, \text{\rm Re}\, \lambda < 0\}.
\]
Assume that
\begin{enumerate}
	\item There exists $\gamma > 0$ such that
	\[
	\inf_{\lambda \in \Sigma_+}  \text{\rm Re}\, \lambda > \gamma, \quad \sup_{\lambda \in \Sigma_-}  \text{\rm Re}\, \lambda < -\gamma
	\]
	\item The set $\Sigma_0$ consists of a finite number of eigenvalues with finite algebraic multiplicities.
\end{enumerate}
\end{assumption}
Using the notation of these authors, we rewrite \eqref{eq:locale} around $\params_0$ with $\params=\params_0+\rho$ as
\begin{equation}\label{eq:ourse}
	\frac{dq}{dt}= \mL q + \mR(q,\rho),
\end{equation}
where the linear operator $\mathbf L$ is given by
\[
\mathbf L \defe \mF^{\params_0}_{\barv\left(p_\infty^{\params_0}\right)} + \mB^{\params_0}\defe \mF_\infty+\mB
\]
with $\mathbf B^{\params_0}$ defined
 by \eqref{eq:Be}. Finally, the nonlinear operator $\mathbf R$ is defined as
 \begin{equation}\label{eq:RIooss}
 \mR(q,\rho) = \mF^{(\params_0+\rho)}_{\barv\left(p_\infty^{\params_0}+q\right)}q - \mL q.
 \end{equation}
Let us define the Hilbert spaces \[\mathcal Z \defe  D(\mathbf F_\infty)  \cap  \ker\int_{\mathbb R^2}\] and \[\mathcal{X} \defe\mathcal Y \defe L^2(e^{\Phi^{\params_0}})  \cap  \ker\int_{\mathbb R^2}.\]  $D(\mathbf F_\infty)  = \mS^{-1}H^2(e^{-\Phi^{\params_0}})$ is defined in theorem~\ref{theo:Astarsemi}  and
we have with continuous embeddings (the second being trivial):
\[
\mathcal Z \hookrightarrow \mathcal{Y} \hookrightarrow \mathcal{X}.
\]  
In the formalism of \cite{haragus_local_2010}, it is known as a \textit{quasilinear formulation}.

The second hypothesis concerns the existence of an upper bound for the operator norm of the resolvent of $\mathbf L_h$, the restriction of $\mathbf L$ to $\mathcal X_h = \mathbf P_h \mathcal X$, on the imaginary axis (we use the notation of section~\ref{section:results}). This is because we are in the quasilinear case where $\mathcal X = \mathcal Y$.
\begin{assumption}\footnote{This hypothesis is sufficient in the case where $\mathcal X$, $\mathcal Y$ and $\mathcal Z$ are Hilbert spaces, as shown in \cite[hypothesis 2.15, remark 2.16]{haragus_local_2010}}\label{hypo:HI2.15}
There exist positive constants $\omega_0 > 0$ and $c > 0$	such that, for all $\omega \in \mathbb R$ with $|\omega| \geq \omega_0$, $i \omega$ belongs to the resolvent set of $\mathbf L_h$ and
\[
\| (i \omega - \mathbf L _h)^{-1} \|_{\mathcal L(\mathcal X)} \leq \frac{c}{|\omega|}.
\]
\end{assumption}
Let us now verify that these hypotheses are satisfied in our case.
\subsection{Verification of assumption~\ref{hypo:HI2.1}}\label{section:A3-elec}
\begin{proof}
By theorem~\ref{theo:totalanalytic}, $\mathbf L \in \mathcal L(\mathcal Z,\mathcal X)$. We also have $\mathbf R(0,0)=0$.
Let us now prove that $\mathbf R \in C^2(\mathcal Z\times \mathbb{R}^7, \mathcal X)$ and $D_q\mathbf R(0,0)=0$.
Recall that 
\[\mR(q,\rho) = \left(\mL^{(\params_0+\rho)}-\mL\right)q + \mathbf Q^{(\params_0+\rho)}(q).\]
A simple computation shows that, for $q_0 \in \mathcal Z$, $D_q\mathbf R(q_0,\rho)$ is the linear map:
\[
q \in \mathcal Z \to {-J} (\barv(q) \partial_v q_0 + \barv(q_0) \partial_v q) + \left(\mL^{(\params_0+\rho)}-\mL\right)q\ \in L^2(e^{\Phi}).
\]
Indeed, the remainder is then $\barv(q)\partial_vq$ which is $O(\|q\|_{\mathcal Z}^2)$.
This differential is continuous because of lemmas~\ref{lem:Thetaelec} and \ref{lem:partialvcont} and satisfies $D_q\mathbf R(0,0)=0$.

Finally, regarding $D^2\mathbf R$, another simple computation shows that, for $q_0 \in \mathcal Z$, $D_{qq}^2\mathbf R(q_0,\rho)$ is the bilinear map (there is no remainder because the functional is quadratic):
\[
(q_1,\,q_2) \in \mathcal Z \times  \mathcal Z \to {-J} (\barv(q_1) \partial_v q_2 + \barv(q_2) \partial_v q_1)\ \in L^2(e^{\Phi}),
\]
which is also continuous because of lemmas~\ref{lem:Thetaelec} and \ref{lem:partialvcont}.
As $\mR$ is affine in $\rho$, we find that $\mathbf R$ is $C^\infty(\mathcal Z \times\mathbb R^7, \mathcal X)$.
\end{proof}

\subsection{Verification of assumption~\ref{hypo:HI2.4}}
\begin{proof}
This is a direct consequence of \cite{engel_one-parameter_2006}[corollary V.3.2] which states that the spectrum of the generator of an eventually compact semigroup is a countable set of eigenvalues with finite algebraic multiplicity. Moreover $\{\lambda \in\Sigma(\mL),\ \Re(\lambda)\geq r\}$ is finite for every $r\in\mathbb R$.
\end{proof}

\subsection{Verification of assumption~\ref{hypo:HI2.15}}
\begin{proof}
	It is clear that the resolvent satisfies
	\begin{equation}\label{eq:bound}
	\| R(i\omega, {\mathbf{L}}_h)\|_{\mathcal L(\mathcal X)} \leq \| R(i\omega, {\mathbf{L}}_h)\|_{\mathcal L(\mathcal X_0)}+\| R(i\omega, {\mathbf{L}}_h)\|_{\mathcal L(\mathcal X_h)}.
	\end{equation}
	Since $R(i\omega, {\mathbf{L}}_h)_{|\mathcal X_0}=\frac{1}{i\omega}\text{Id}$, we have
	\begin{equation}\label{eq:X0}
	\| R(i\omega, {\mathbf{L}}_h)\|_{\mathcal L(\mathcal X_0)} = \frac{1}{|\omega|}.
	\end{equation}
We use the notations of section~\ref{section:results}.  For every $\lambda \notin \Sigma$, $R(\lambda,\mathbf L)\mathcal X_h \subset \mathcal X_h$, and hence $R(\lambda,\mathbf L){|\mathcal X_h} = R(\lambda,\mathbf L_h)$. Since $\mathcal X_h$ is invariant under $\mathbf T_{\mathbf L}(t) = e^{t \mathbf L}$ it follows that $\mathbf T_h(t)=e^{t \mathbf L}{|\mathcal X_h}$ defines a $C_0$-semigroup on $\mathcal X_h$ and $\mathbf L_h$ is its generator, hence $\mathbf T_h(t) = \mathbf T_{\mathbf L_h}(t)$. Moreover, $\mathbf T_{\mathbf L_h}(t)$ is analytic (because $\mathcal Z_h$ is closed and invariant under $\mathbf L_h$) and compact because $\mathbf T_{\mathbf L}(t)$ is. We conclude that $\mathbf L_h$ generates an analytic and compact $C_0$-semigroup on $\mathcal X_h$ with domain $\mathcal Z_h$.

We next apply \cite{pazy_semigroups_2010}[theorem II.5.2 (c)], which provides the resolvent estimate for an analytic uniformly bounded semigroup.
Being strongly continuous, $\mathbf T_{\mathbf L_h}(t)$ satisfies
\[
\norm{\mT_{\mL_h}(t)}_{\mathcal X_h}\leq M e^{w t}
\]
for some $M\geq 1$ and $w\geq 0$. Then $\{\Re \lambda > w\}$ is contained in the resolvent set of $\mathbf L_h$.

We rescale the semigroup $\mT_{\mL_h}(t)$ by $e^{-(w+\varepsilon)t}$, for small $\varepsilon>0$. The new semigroup has generator $\tilde{\mathbf L}_h := \mathbf L_h -(w+\varepsilon)$ whose spectrum is equal to $\Sigma(\mathbf L_h) -w-\varepsilon$, and therefore 0 is in the resolvent set $\rho(\tilde{\mathbf L}_h)$ of $\tilde{\mathbf L}_h$. Let $\tilde \Sigma$ be the cone $\{ \lambda : |\text{\rm arg}(\lambda) | < \frac{\pi}{2}+\delta\} \cup \{ 0 \}$ such that $\rho(\tilde{\mathbf L}_h) \supset \tilde{\Sigma}$ (such a cone exists since $\mathbf L_h$ and therefore $\tilde{\mathbf{L}}_h$ is analytic). Because the spectrum of $\mathbf L_h$ is $\Sigma_+ \cup \Sigma_-$, $-(w+\varepsilon)+i \omega \in \rho(\tilde{\mathbf L}_h)$ for all $\omega > 0$.

Since $\tilde\mL_h$ is uniformly bounded (because of the rescaling) and analytic, by
\cite{pazy_semigroups_2010}[theorem II.5.2 (c)], there exists $M > 0$ such that for every $\lambda \in \rho(\tilde{\mathbf{L}}_h)$, $\lambda \neq 0$,
\[
\| R(\lambda, \tilde{\mathbf{L}}_h)\|_{\mathcal X_h} \leq \frac{M}{|\lambda|}
\]
for all nonzero $\lambda \in \tilde{\Sigma}$. But $R(\lambda, \tilde{\mathbf{L}}_h) = R(\lambda + w+\varepsilon, \mathbf L_h)$ so that if we choose $\lambda = -w-\varepsilon + i\omega$, $\omega > 0$, we obtain
\[
\forall \omega > 0, \quad \| R(i\omega, \mathbf L_h) \|_{\mathcal X_h} \leq  \frac{M}{|-w-\varepsilon + i\omega|} \leq \frac{M}{|\omega|},
\]
since $|-w-\varepsilon + i\omega| \geq |\omega|$ for all $w,\,\varepsilon \in \mathbb{R}$.

Combining this with \eqref{eq:bound} and \eqref{eq:X0}, we obtain assumption~\ref{hypo:HI2.15}.
We are now in a position to prove theorem~\ref{theo:center}:

\begin{proof}{\bf of theorem~\ref{theo:center}}
Since assumptions~\ref{hypo:HI2.1}--\ref{hypo:HI2.15} are satisfied, the theorem follows from \cite[theorem 3.3]{haragus_local_2010}.
\end{proof}
\end{proof}
\section{Principle of linearised stability}\label{sect:gpls}

In this section, we keep the parameters $\params$ fixed. We recall \eqref{eq:locale}
\[
\partial_t q = \mathbf F_{\barv(p_\infty^{\params})}^{\params} q + \mathbf{B}^{\params} q + \mathbf{Q}^{\params}(q) 
\]
where the linear operator $\mathbf{B}^{\params}$ is given by \eqref{eq:Be}
\[
\mathbf B^{\params} q := J \barv(q)\partial_v  p_\infty^{\params},
\]
and the nonlinear operator $\mathbf Q^{\params}$ is given by \eqref{eq:Re}
\[
\mathbf Q^{\params}(q) := J\barv(q)\partial_v  q.
\]
We also recall the potential $\Phi$ defined by \eqref{eq:Phi}
\[
	\Phi := -\int G_1^{\barv(p_\infty^{\params})}(v,w) \,d v + \frac{a}{2}  w^2
\]
and the two Hilbert spaces
\[
\mathcal X \defe L^2(e^{\Phi})\cap \ker \int_{\mathbb R^2},\quad \mathcal Z \defe \mathbf{S}^{-1} H^2(e^{-\Phi})\cap \ker \int_{\mathbb R^2}.
\]
We denote by $\mathcal{MR}_r(\mathcal X)$\footnote{For the definition of maximal $L^r$-regularity and of the class $\mathcal{MR}_r(\mathcal X)$, see definition~\ref{def:max-reg}} the space of operators on $\mathcal X$ with maximal $L^r$-regularity.
\begin{lemma}\label{lem:MR}
	For every $q \in \mathcal X$ and $r\in(1,\infty)$, the operator $\mathbf \mF_{\barv(p_\infty^{\params})}^{\params} + \mathbf B^{\params}  + J \partial_v(\barv(q)\cdot )$ belongs to $\mathcal{MR}_r(\mathcal X)$.
\end{lemma}
\begin{proof}
$\mF_{\barv(p_\infty^{\params})}^{\params} + \mB^{\params}$ generates a positive analytic compact $C_0$-semigroup on $L^2(e^{\Phi})$ by the proof of corollary~\ref{cor:Bstarelecbounded}. By \cite{Weis2001}[remark 4.9(c)], the operator $\mF_{\barv(p_\infty^{\params})}^{\params} + \mB^{\params}$ has maximal $L^r$-regularity on $L^2(e^{\Phi})$.	Since $\mathcal X$ is a closed invariant subspace of the semigroup
generated by $\mF_{\barv(p_\infty^{\params})}^{\params} + \mB^{\params}$, the part of $\mF_{\barv(p_\infty^{\params})}^{\params} + \mB^{\params}$ in $\mathcal X$ also has maximal $L^r$-regularity on $\mathcal X$.

We have proved in lemma~\ref{lem:partialvcont} that $\partial_v( \cdot ) \in \mathcal L(\mathcal Z, \mathcal X)$  and this implies that every frozen operator $\mathbf \mF_{\barv(p_\infty^{\params})}^{\params} + \mathbf B^{\params} + J \partial_v(\barv(q)\cdot )$ belongs to $ \mathcal{MR}_r(\mathcal X)$, as a bounded perturbation of an element of $\mathcal{MR}_r(\mathcal X)$.	
\end{proof}

\rem{Weighted Lp-Spaces, page 106. $L_{r,\mu}((0,T);\mathcal Z) = \{u\ |\ t^{1-\mu}u\in L_r(\mathbb R_+; \mathcal Z)\}$ avec $1/r<\mu\leq 1$}
\rem{Def interpolation \cite{pruss_moving_2016} p.128. prop4.3.6 dit que $D(A)\subset$ interpolation space.}

We next prove proposition~\ref{prop:stability}, for which we need the following theorem.
\begin{theorem}\label{th:inv-isolated}
	Any invariant distribution $p_\infty$ of \eqref{eq:mf-elecMeMo} belongs to $\mathcal Z$. If $\rm ker(\mL)=\emptyset$, then $p_\infty$ is isolated in $\mathcal Z$.
\end{theorem}
\begin{proof}
	The fact that $p_\infty$ belongs to $\mathcal Z$ was proved in corollary~\ref{cor:pinftyinH2}. Using \eqref{eq:ourse} we show that $q=0$ is an isolated solution in $\mathcal Z$ of $\mL q +\mR(q,0)=0$. 
	Under the assumption $\ker(\mL)=\emptyset$, this is equivalent to
	\[
	G(q)\defe q+\mL^{-1}\mR(q,0) = 0.
	\]
	This mapping belongs to $C^1(\mathcal Z)$ by section~\ref{section:A3-elec}. Its differential at $q=0$ is $d_qG(0)=Id$.
	By the local inversion theorem, $0$ is an isolated solution in $\mathcal Z$ and the proof is complete.
\end{proof}

\begin{proof}[Proof of proposition~\ref{prop:stability}]
$0$ is an isolated stationary solution by theorem~\ref{th:inv-isolated}.
We apply \cite{pruss_moving_2016}[theorem 5.3.1]  to
\[
\dot q =\mL q +\mathbf Q(q)
\] 
Let $\mathcal V_q$ be an open subset of the real interpolation space $(\mathcal X,\mathcal Z)_{1-1/r,r}$ (in fact, we can choose $\mathcal V_q = (\mathcal X,\mathcal Z)_{1-1/r,r}$). To apply \cite{pruss_moving_2016}[theorem 5.3.1], we have to prove that the pair $({A}, F)$ satisfies $({A}, F)\in C^{1}(\mathcal V, \mathcal L(\mathcal Z,\mathcal X)\times \mathcal X)$, where $A(q_1)q_2\defe -\mL q_2 - J\barv(q_1)\partial_v q_2$ and $F(q)\defe 0$. The map $q_1\mapsto A(q_1)$ is affine; hence it is Fréchet differentiable provided the differential operator is bounded, which is the case since $A(q_1)\in \mathcal L(\mathcal Z,\mathcal X)$ by theorem~\ref{theo:totalanalytic}.
Then $dA(q_1)\cdot q_2 = -J\barv(q_1)\partial_vq_2$. It follows that $A\in C^1(\mathcal V, \mathcal L(\mathcal Z,\mathcal X))$.
{Then the linearised operator $A_0$, defined in \cite{pruss_moving_2016}[section 5.3] by
$A_0 q\defe A(0)q + (dA(0)\cdot q)-dF(0)q = -\mL q$, has spectrum contained in $\{\Re > 0\}$ by assumption. Finally, $A_0 \in \mathcal{MR}_r(\mathcal X)$ by lemma~\ref{lem:MR}.}
The proposition is then a direct application of \cite{pruss_moving_2016}[theorem 5.3.1, remark 5.3.2].
\end{proof}

To prove proposition~\ref{prop:uniqueFP}, we need the following result.
\begin{proposition}\label{prop:uni}
	Let $0<K<3a/4$ and $T > 0$.
	For every $\mu_0$ such that $e^{K\norm{x}^2}\in L^1(\mu_0)$, there exists $\varphi \in C^0([0,T],\mathbb R^+)$ such that for every $\tau \in (0,T]$ \eqref{eq:nlFP} has a unique weak solution in the class
	\[
	\mathcal M_{\tau, \varphi} \defe \{\mu_t(dx)dt,\mu_t\in\mathcal P(\mathbb R^2),\ \int_{\mathbb R^2} Vd\mu_t\leq \varphi(t) \ \forall t \in [0,\tau]\},
	\]
	where a weak solution is such that (see \eqref{eq:lhs} for the expression of $\mF_{\barv(\mu)}^*$)
	\[
	\mu_t(\phi)-\mu_0(\phi) = \int_0^t \int_{\mathbb R^2}\mF_{\barv(\mu_s)}^*\phi d\mu_sds
	\]
	for all $\phi\in C^\infty_c(\mathbb{R}^2)$ and for almost all $t\in[0,\tau]$.
\end{proposition}
\begin{proof}
	We apply \cite{bogachev_distances_2016}[corollary 4.1]. 
	For $\varphi,\tau$ and $\mu\in \mathcal M_{\tau, \varphi}$, let $b(\mu, x)\defe (G^{\bar v(\mu)}_1(x), G_2(x))$.
	From lemma~\ref{lem:lyapunovLhs}, we find that
	\[
	\langle b(\mu,x),x\rangle \leq C_{\barv(\mu)} -\beta \norm{x}^2
	\]
	From the proof of the lemma, we observe that
	\[
	C_{\barv(\mu)} \leq C(1+\barv(\mu)^2).
	\]
	Since $\mu \in \mathcal M_{\tau, \varphi}$, Cauchy--Schwarz gives
	\[
	\barv(\mu)^2 \leq  \int_{\mathbb R^2} Vd\mu_t\leq \varphi(t), 
	\]
	so that
	\[
	\langle b(\mu,x),x\rangle \leq C(1+\varphi(t)) -\beta \norm{x}^2
	\]
	for all $0<\beta<3a/2$, independently of $\barv(\mu)$. Hence, if $0<K<3a/4$, we can find $3a/2>\beta>2K$ such that the previous inequality is satisfied, which is the first requirement for applying \cite{bogachev_distances_2016}[corollary 4.1].
	We also have
	\[
	| b(\mu,x)-b(\nu,y) |=J |\barv(\mu-\nu) | \leq J\norm{(1+\norm{x})(\mu-\nu)}_{TV}
	\]
	using $| x_1|\leq 1+\sqrt{x_1^2+x_2^2}$. The two conditions of \cite{bogachev_distances_2016}[corollary 4.1] are thus satisfied, and the lemma follows.
\end{proof}
\begin{proof}[Proof of proposition~\ref{prop:uniqueFP}]
	We rely on proposition~\ref{prop:uni}.
	We have to show that $p_0\in (\mathcal X,\mathcal Z)_{1-1/r,r}$ is such that $\exp(K\norm{\cdot}^2)p_0\in L^1(\mathbb R^2)$ for some $K\in(0,3a/4)$. Choose the probability density $p_0\in(\mathcal X,\mathcal Z)_{1-1/r,r} \subset \mathcal X$. Recall from the proof of theorem~\ref{theo:metafune} that $\Phi(v,w)\geq c_1 v^4+c_2 w^2+c_3$ with $c_2=\frac{a}{2\sigma_v^2}>0, c_1>0, c_3>0$. Then, by Cauchy-Schwarz
	\[
	\int e^{K V(x)}p_0(x)\,dx = \int e^{K V(x) - \Phi(x)/2} p_0(x) e^{\Phi(x)/2} \,dx \leq \left( \int e^{2K V(x) - \Phi(x)} \,dx \right)^{1/2}\,\|  p_0 \|_{\mathcal X} <\infty
	\]
	if $0<K<c_2/2$, the integral on the right-hand side of the inequality is finite, and since we can choose $K$ as small as we wish, the proof is complete.
	\end{proof}
\section{Numerical bifurcation analysis of the mean-field equations}\label{section:numerics}
This section illustrates how the theory we have developed can be used to predict interesting behaviours of large fully connected networks of FitzHugh--Nagumo neurons.

We would like to emphasise that our theoretical results explain the success of the numerical methods and provide a rigorous foundation for the numerical tools we have developed. In particular, the existence of a centre manifold established in section~\ref{section:centermanifold} relies on the fact that the linear operator $\mathbf L$ is sectorial, which in turn guarantees compactness of both its resolvent and the associated semigroup.

A similar structure underlies the numerical method. Although direct linear solvers are feasible for the discretisation sizes considered in this work, they are significantly slower than the preconditioned iterative solvers used here. For example, when computing the invariant distributions using the Newton algorithm, the linear system to be solved has the form $(\Delta_d + \mathbf{C})\phi = \psi$, where $\mathbf C$ and $\Delta_d$ are the discretisations of the divergence and the Laplacian, respectively, in \eqref{eq:mf-elecMeMo}. We apply a preconditioner $\mathbf P = \Delta_d^{-1}$, precomputed once via an LU factorisation. This transforms the system into
\[
\phi + \Delta_d^{-1}\mathbf{C}\phi = \Delta_d^{-1}\psi,
\]
for which iterative methods (e.g. GMRES in \cite{saad_numerical_2011}) perform efficiently, since $\Delta_d^{-1}\mathbf{C}$ is the discretisation of a compact operator. Without preconditioning, however, the iterative solver converges very slowly due to the large number of required iterations. For the computation of periodic orbits with standard shooting, the linear equation to solve is essentially
\[
\phi - \mT_{\mL}(t_0)\phi = \psi
\]
for some $t_0>0$. Since $\mT_{\mL}(t_0)$ is compact, for the numerical discretisation of the previous equation, the iterative solver converges quickly and no preconditioner is needed.

We study the effect of the coupling parameter $J$ appearing in \eqref{eq:elecMiMo}; the parameter $b$ appearing in the second equation in \eqref{eq:FN}; the noise intensity, \ie the parameters $\sigma_v$ and $\sigma_w$; and the injected current $I_{ext}$ appearing in the first equation in \eqref{eq:FN}, on the solutions to the mean-field equations. This is done numerically using the package \texttt{BifurcationKit} \cite{veltz:hal-02902346}, Version 0.8, in the \href{https://julialang.org}{Julia} programming language. The basic idea is to start from an invariant distribution (denoted ID in the sequel), which is known to exist by theorem~\ref{theo:invvlasovelec}, and to continue it as one of the above parameters varies. Along this curve of invariant distributions, \texttt{BifurcationKit} allows us to determine the stability of these equilibria and to detect and characterise the codimension-one bifurcations, generically folds and Andronov--Hopf bifurcations. Having found, say, an Andronov--Hopf bifurcation, we can continue it by varying a second parameter to obtain a curve of Andronov--Hopf bifurcations. \texttt{BifurcationKit} allows us to determine the criticality of these bifurcations as well as other relevant parameters that characterise the corresponding periodic orbits emanating from the bifurcation point. These periodic orbits are periodic solutions (in law) to the mean-field equations \eqref{eq:mf-elecMeMo} or \eqref{eq:nlFP}, and their existence indicates that the neurons in the finite-size network may synchronise.

\subsection{Numerical methods}

\subsubsection{Computing and continuing the stationary solutions and their bifurcations}
Computing the stationary distributions of \eqref{eq:mf-elecMeMo} is equivalent to solving the corresponding nonlinear Fokker--Planck equation $\mathbf F_{\barv(p)} p=0$ \eqref{eq:dtmu} with respect to the unknown density $p\in \mathrm L^1(\mathbb R^2)$, $p \geq 0$. 
We discretise the right-hand side of \eqref{eq:dtmu} over a grid defined in a rectangle $R:=[v_{min},\,v_{max}] \times [w_{min},\,w_{max}]$ using first- and second-order finite volume methods (FVM), following \cite{abo_can_2023}. We thus obtain a system of nonlinear equations in the values of the function $p$ at the points of the grid. We then solve this system with a Newton method while enforcing the constraint $\int_R p= 1$.

The main difficulty in applying the Newton algorithm is solving the associated linear system, here using a preconditioned GMRES algorithm \cite{barrett_templates_1994}. The preconditioner is an LU factorisation of the sparse Jacobian matrix, which is updated along the branch when the convergence is slow.
The eigensolver uses a shift-invert iterative strategy together with the Arnoldi method \cite{saad_numerical_2011} with the computation of the inverse based on the preconditioned linear solver we just described.

\begin{figure}[!h]
	\includegraphics[width=0.9\textwidth]{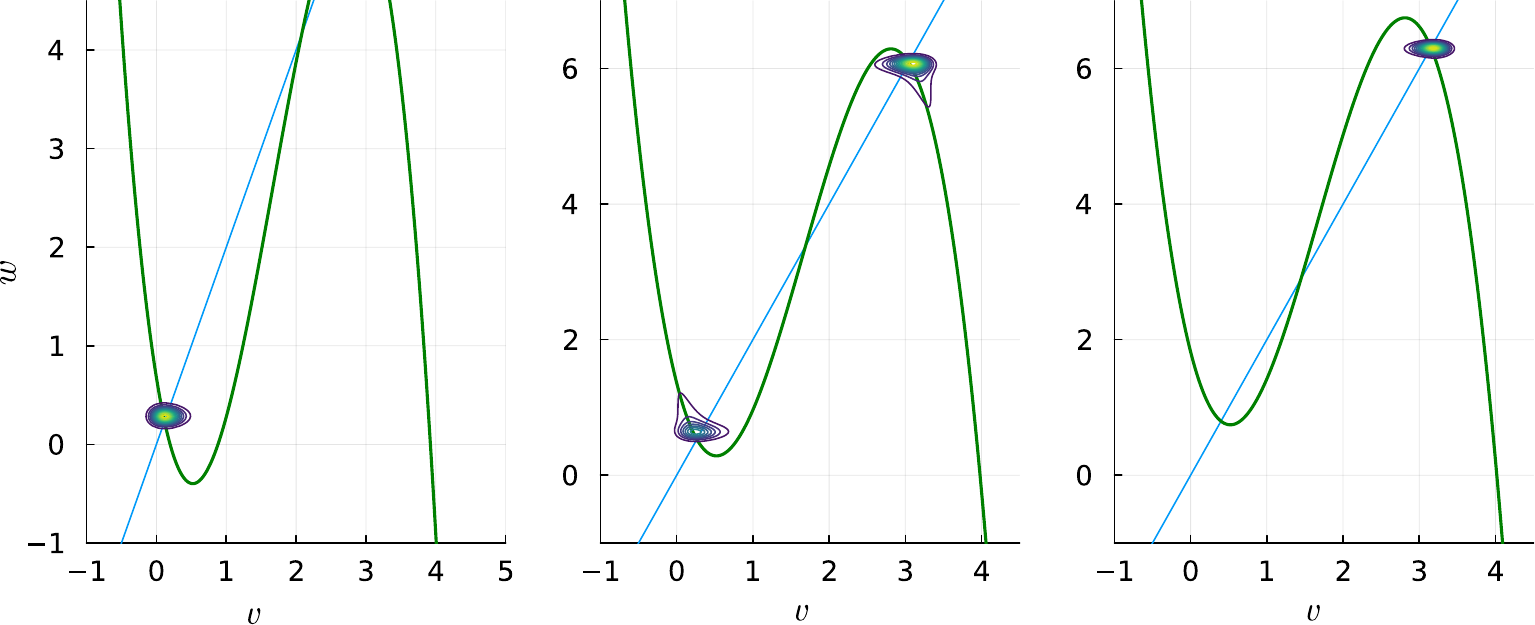} 
	\caption{Example of stationary distributions of \eqref{eq:mf-elecMeMo}. The values of $p_\infty$ are shown in the $(v, w)$ plane as sets of iso-contours. We also show the two nullclines, the cubic $v$-nullcline and the linear $w$-nullcline. Note that the probability mass concentrates near some of the points of intersection of these two curves, the equilibria of the isolated neuron model. When these equilibria are stable, the probability mass concentrates in their vicinity. These distributions also correspond to three points on the curve shown in figure~\ref{fig:elec-codim2} (left), obtained by intersecting the curve with the vertical line of equation $I_\text{ext} \approx 0.69$ (not shown). They are stable, unstable and stable, respectively. Parameters: $\sigma_v = 0.32,
		a = 0.075,
		b = 0.15,
		\lambda = 4,
		I_\text{ext} \approx 0.69,
		J = 0.6589,
		\sigma_w = 0,
		$ and $N_v=500, N_w=1000$.
		Domain $R=[-2,6]\times[-3,10]$.
	}
	\label{fig:invariant}
\end{figure}

We show in figure~\ref{fig:invariant} three stationary solutions $p_\infty$.
Once such a solution has been computed, we can continue it by varying one parameter, for example the injected current $I_{ext}$. Figure~\ref{fig:elec-codim2} (left) shows such a continuation curve. On this curve, two codimension-one fold bifurcations are shown (in blue) as well as two Andronov--Hopf bifurcations (in red) where periodic solutions appear. The stability of the stationary solution is also indicated by the curve thickness, with thick lines indicating stability and thin lines indicating instability.

\begin{remark}
	After each computation, we verify that the total mass of the solution is one and that no mass reaches the boundary of the rectangle $R$, whose size is chosen so that the system remains contained in $R$. This can be delicate because the dynamics are strongly affected by changes in the parameters, and large domains $R$ yield many unknowns, which we seek to avoid. This is why the different numerical simulations have different domains and discretisation sizes.
\end{remark}

\begin{remark}
	For technical reasons, we use a first-order finite volume method to compute the stationary distributions, their stability and their bifurcations. This allows us to use automatic differentiation whenever possible.
	However, its accuracy is not sufficient---compared with the finite-size network---for computing time-dependent solutions, and we rely on a second-order finite volume method for which automatic differentiation fails, at least for our implementation. We thus implement the Jacobian (\textit{e.g.} the variational equation) analytically.
\end{remark}
\subsubsection{Continuing the fold and Andronov--Hopf bifurcations}
Having detected codimension-one bifurcations, we continue them while varying two parameters, e.g. $\sigma_v$ and $J$.
The computation of the curve of fold/Andronov--Hopf bifurcations is based on the minimally augmented formulation (see \href{https://bifurcationkit.github.io/BifurcationKitDocs.jl/dev/codim2Continuation/}{documentation of \texttt{BifurcationKit}}) and the linear solver is a preconditioned Jacobian-free linear solver described above. Along these curves, codimension-two bifurcations (cusp, Bogdanov--Takens and Bautin) are detected.

\begin{figure}[!h]
	\includegraphics[height=0.25\textheight]{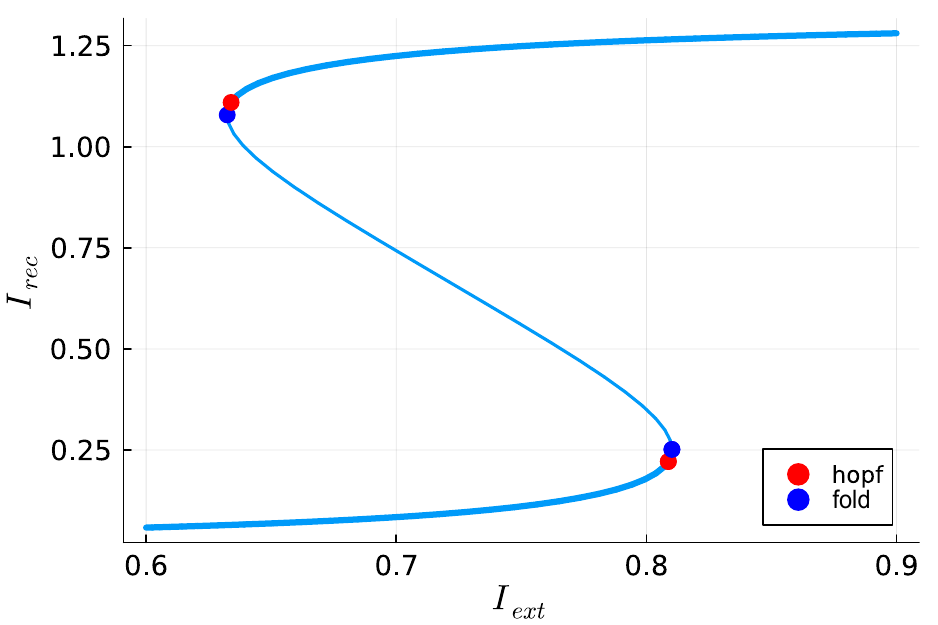}
	\includegraphics[height=0.25\textheight]{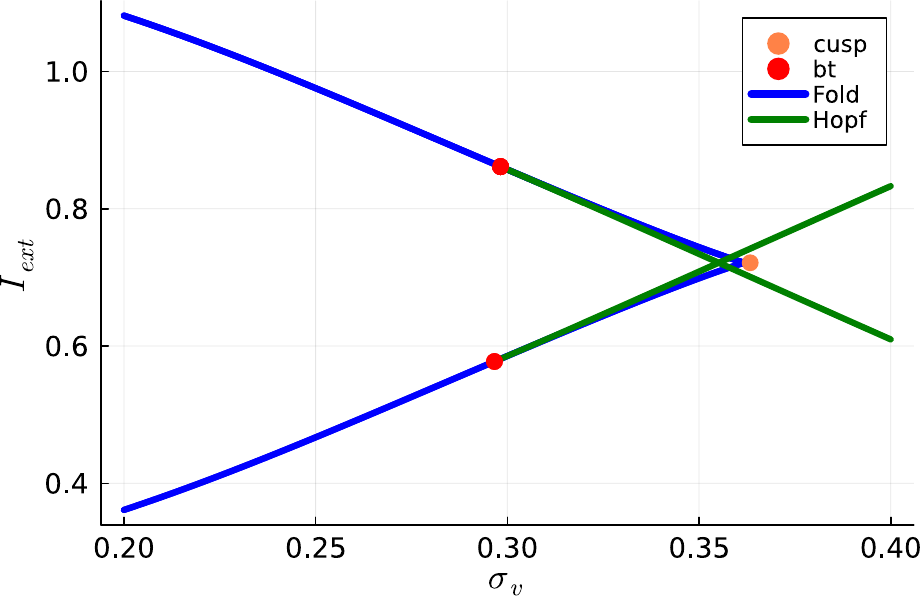} 
	\caption{Left: curve of invariant distributions for \eqref{eq:mf-elecMeMo} as a function of the injected external current $I_{ext}$. We denote by $I_{rec} = J\cdot \mathbb E(v)$ the recurrent current. Thickness indicates stability (thick = stable, thin = unstable). Right: curves of fold (blue) and Andronov--Hopf (green) bifurcations in the plane $(\sigma_v,I_{ext})$. 
	Points labelled "bt" indicate Bogdanov--Takens bifurcations.
	Thick Andronov--Hopf curves are for supercritical Andronov--Hopf bifurcations. 
	Parameters:
	$\sigma_v = 0.32,
	a = 0.075,
	b = 0.15,
	\lambda = 4,
	I_\text{ext} = 0.6,
	J = 0.6589,
	\sigma_w = 0,
	$ and $N_v=500, N_w=1000$.
Domain $R=[-2,6]\times[-3,10]$.
	}
	\label{fig:elec-codim2}
\end{figure}

For example, we obtain a curve of fold bifurcations along which new codimension-two bifurcation points can be detected. Figure~\ref{fig:elec-codim2} (right) shows the curve of folds obtained by continuing the two fold bifurcations shown in figure~\ref{fig:elec-codim2} (left). The intersection of the corresponding curves at the orange point labelled “cusp” indicates the presence of a cusp bifurcation.

Just as in the case of the fold bifurcations, we can continue the two Andronov--Hopf bifurcations indicated by the red points in figure~\ref{fig:elec-codim2} (left) by varying the parameters $\sigma_v$ and $J$. We obtain the green curves of Andronov--Hopf bifurcations in figure~\ref{fig:elec-codim2} (right), which intersect the blue curves of fold bifurcations at two points shown in red and labelled "bt", indicating the presence of two Bogdanov--Takens bifurcations.

\begin{remark}
	The computations run in parallel on a single MacBook Pro laptop with an Apple M2 processor. Computing a curve of invariant distributions (such as fold or Andronov--Hopf) takes 15--30 minutes, since computing the spectrum is time-consuming. Continuing the invariant distributions alone is very fast. Computing a curve of bifurcations takes about one hour with the fine grid discretisation that we used. Finally, computing the curve of periodic orbits, see below, is much more time-consuming with the discretisation that we used.
\end{remark}

\subsubsection{Continuing periodic orbits} 
The periodic orbits that appear at Andronov--Hopf points are time-periodic probability densities $p(t, v, w)$.
As mentioned above, they are very important since oscillations of the law of the solutions to \eqref{eq:mf-elecMeMo} indicate synchronous oscillations of the underlying populations of neurons.
 
More specifically, the numerical flow is computed using the method SSPRK43, with adaptive time stepping, from the Julia package \texttt{OrdinaryDiffEq}. The periodic orbits are computed using the standard shooting method (see \href{https://bifurcationkit.github.io/BifurcationKitDocs.jl/dev/periodicOrbitShooting/}{documentation of \texttt{BifurcationKit}}) with one section and the Jacobian-free method. The Jacobian-vector product, or differential, of the flow is computed by solving the variational equation. We use a second-order finite-volume scheme for computing the periodic orbits since it is much more accurate (see figure~\ref{fig:cmp1}).

Figure~\ref{fig:periodic-orbit-elec} shows results of these computations. In the left part of the figure, we show a curve (red) of IDs computed while varying the coupling parameter $J$, as explained in the previous sections. At around $J = 0.475$, the invariant distribution loses its stability and
we detect an Andronov--Hopf bifurcation creating a periodic orbit which we continue while increasing $J$ (curve in light brown). This figure also shows some comparisons with the particle system, which we discuss later.

\subsection{More results and remarks}
We note that figure~\ref{fig:elec-codim2} (left) shows values of the parameter $I_{ext}$ featuring bistable IDs. 
The intersections of the Andronov--Hopf and fold bifurcation curves, labelled “bt”, correspond to Bogdanov--Takens bifurcations. Furthermore, each of these points gives rise to a curve of homoclinic bifurcations \cite{kuznetsov_elements_2023}, which was not computed here.

Inside the region delimited by the fold curves in figure~\ref{fig:elec-codim2} (right), there exist three IDs, two of which are stable (bistability); see figure~\ref{fig:elec-codim2} (left). Everywhere else, there exists a unique ID.

\begin{figure}[!h] 
	\centering
	\includegraphics[width=0.65\textwidth]{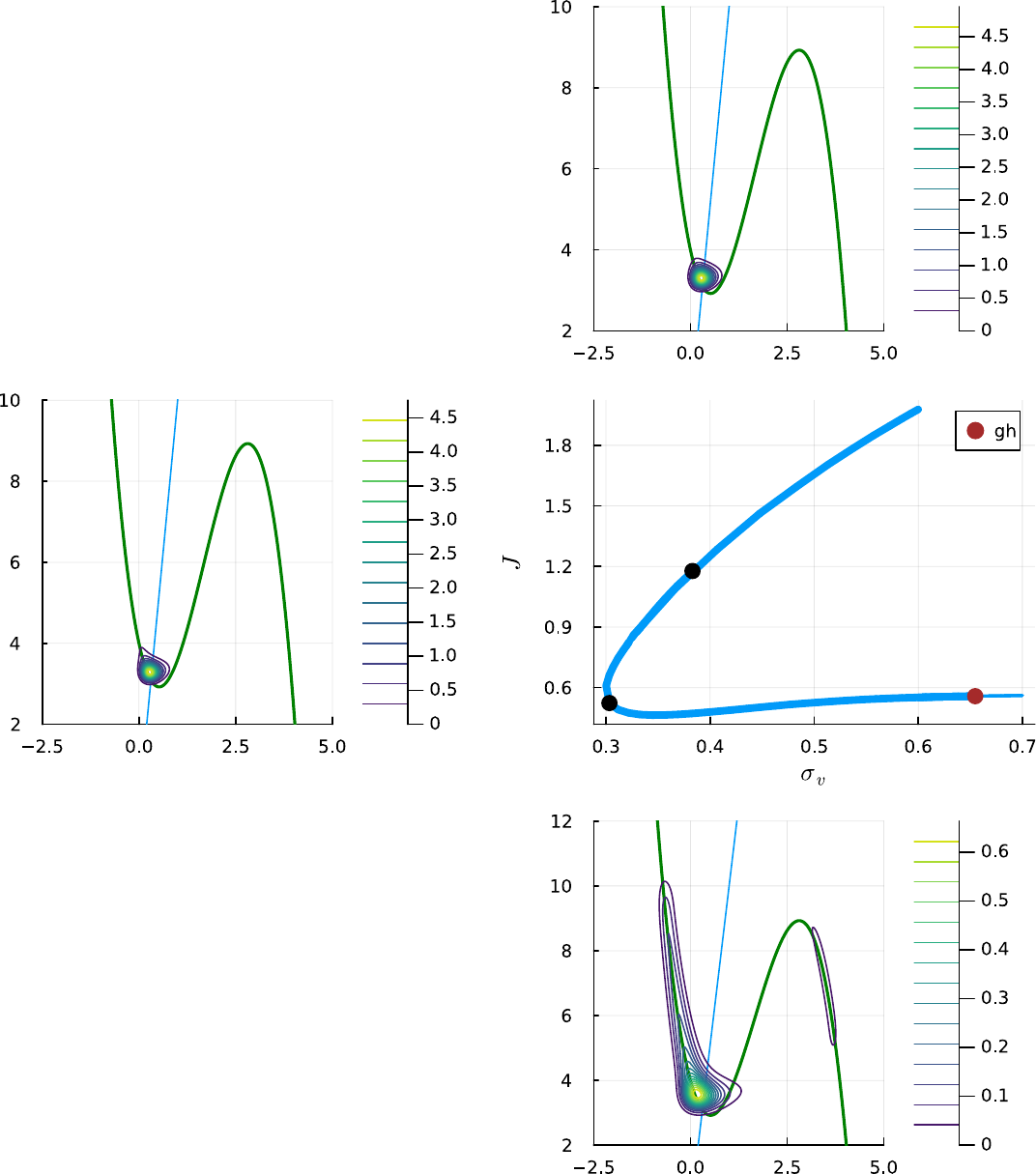}
	\caption{Plot of the curve of Andronov--Hopf bifurcations in the plane $(\sigma_v,J)$ for Equation \eqref{eq:mf-elecMeMo}.
		The thick line is for supercritical Andronov--Hopf bifurcations, the thin one for subcritical. The red point labelled "gh" refers to a Bautin bifurcation point; it occurs at $(\sigma_v,J)\approx (0.65472, 0.5578)$. 
		The ID plotted above corresponds to the top black point on the curve, the one on the left to the leftmost point, and the one below to the Bautin bifurcation point on the right.  Parameters $\sigma_v = 0.6,
			 a = 0.075,
			 b = 0.75,
			 \lambda = 4,
			 I_{\text{ext}} = 4,
			 J = 0.53,
			 \sigma_w = 0,
		$ and $N_v = 1000, N_w=1000$. 
		{Domain $R=[-2.5,5]\times[0,14]$.}
	}
	\label{fig:electric-GH-DI}
\end{figure}

Next, we vary the parameters as shown in figure~\ref{fig:electric-GH-DI}; we show an example of a Hopf curve that is not connected to a Bogdanov--Takens point, unlike the curve in figure~\ref{fig:elec-codim2}. In the corresponding region of the $(\sigma_v,J )$-plane, there is only one curve of Andronov--Hopf bifurcations. This curve contains a codimension-two Bautin bifurcation point (also called a generalised Hopf bifurcation and labelled “gh” in the figure), from which a curve of folds of periodic orbits emanates; the latter was not computed here. Periodic orbits exist inside the region delimited by the Andronov--Hopf curve, whereas none exist outside this region. Finally, the curve does not reach $\sigma_v=0$, indicating that a minimum noise level is required for oscillations to occur.

\begin{figure}[!h]
	\includegraphics[height=0.255\textheight]{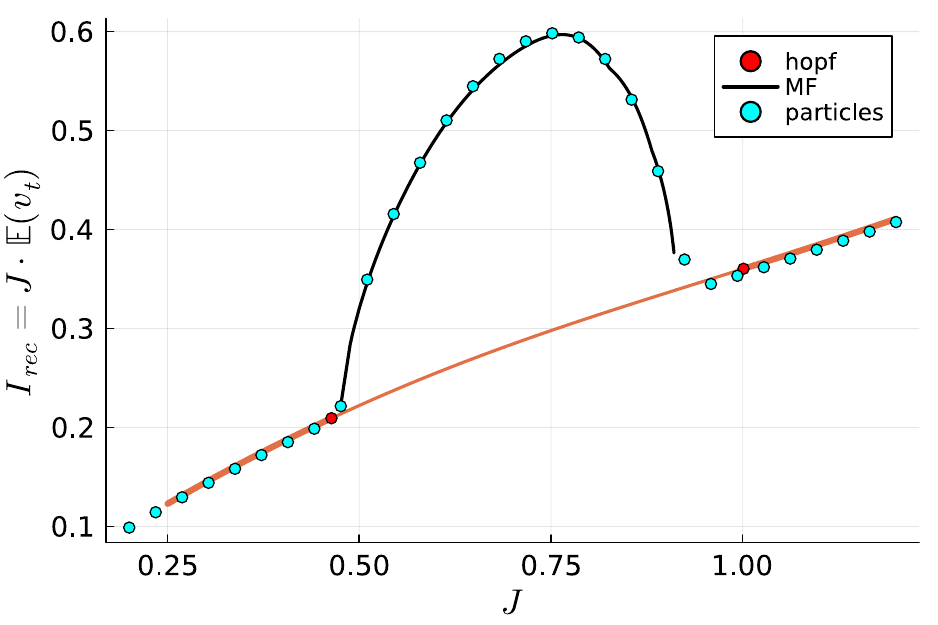}
	\includegraphics[height=0.255\textheight]{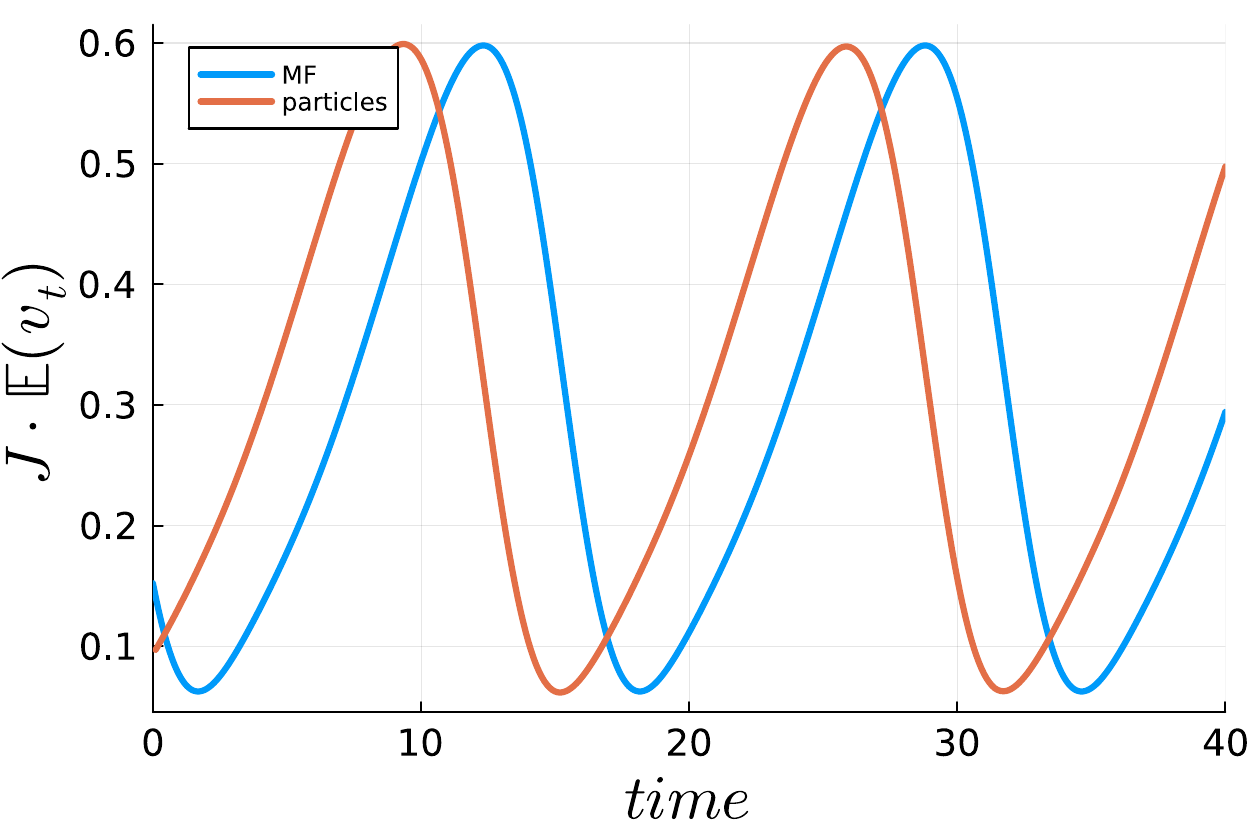}
	\includegraphics[width=0.9\textwidth]{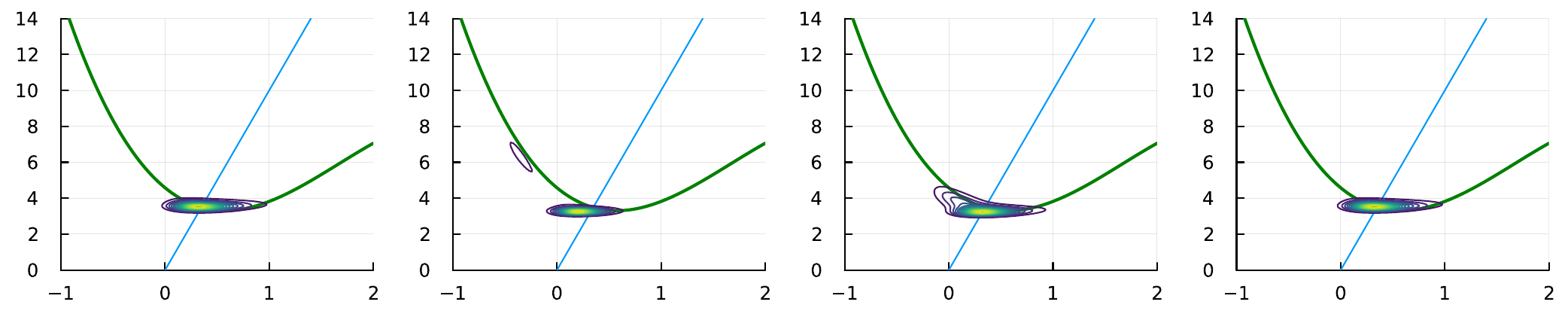}
	\caption{Top left: curve of invariant distributions ($\sigma_v=0.35$) as a function of $J$ (red) and periodic orbits (blue discs, computed with $50\cdot 10^6$ particles; black curve, computed with shooting for \eqref{eq:mf-elecMeMo} and $300 \times 300$ variables). 
		Thick lines are for stable IDs.
		Top right: plot of $J\cdot\mathbb E(v_t)$ along the stable periodic orbit (see left) for $\sigma_v=0.35$ and $J = 0.7641$. 
		Other parameters as in figure~\ref{fig:electric-GH-DI}.
		We used $N_v = 1000, N_w=1000$ for computing the invariant distributions. The amplitude of the periodic orbits is visualised in the right part of the figure: it corresponds to a value of roughly $0.6$ of the maximum of the recurrent current and can also be recovered from the left part of the figure by looking up the value of the recurrent current for the coupling parameter $J=0.7641$.
		Bottom: four zoomed-in snapshots (around the leftmost equilibrium) of the time evolution of the periodic solution $p(t,v,w)$ to \eqref{eq:mf-elecMeMo} corresponding to the top-right curves.}
	\label{fig:periodic-orbit-elec}
\end{figure}

The curves of periodic orbits from the Hopf points of figure~\ref{fig:electric-GH-DI} seem to be connected when $\sigma_v$ is fixed and $J$ is varied. An example of such behaviour is shown in the left part of figure~\ref{fig:periodic-orbit-elec}, for which $\sigma_v=0.35$.

More precisely, in figure~\ref{fig:periodic-orbit-elec}, we continue the invariant distribution by increasing the coupling parameter $J$. At around $J=0.475$, the invariant distribution loses its stability, and we detect a supercritical Andronov--Hopf bifurcation creating a periodic orbit which we continue while increasing $J$, as shown in figure~\ref{fig:periodic-orbit-elec} (left). This is represented by the black curve labelled MF (mean-field), whose height above the ID curve indicates the amplitude of the periodic orbits: it increases, reaches a maximum, and decreases to meet the ID curve at the second supercritical Andronov--Hopf point, where the oscillations disappear.

\section{Mean-field predictions of the activity of the finite-size network}\label{section:predictions}
We now turn to the question of how the bifurcation analysis of the mean-field equations \eqref{eq:nlFP} can be used to predict the behaviour of finite-size networks.

Although, in the large-$N$ limit, the solutions of \eqref{eq:mf-elecMeMo} and \eqref{eq:elecMiMo} coincide, it remains unclear for which values of $N$ the finite network dynamics are well approximated by the mean-field limit. This comparison must also account for the numerical accuracy of the computed solutions of \eqref{eq:nlFP}.

Our numerical experiments indicate that accurate computation requires both a second-order numerical scheme and a relatively fine discretisation of the rectangle $R$ in the $(v,w)$-plane, owing to the presence of the cubic term $v^3$ in the flow.

\begin{figure}[!h]
	\includegraphics[width=0.9\textwidth]{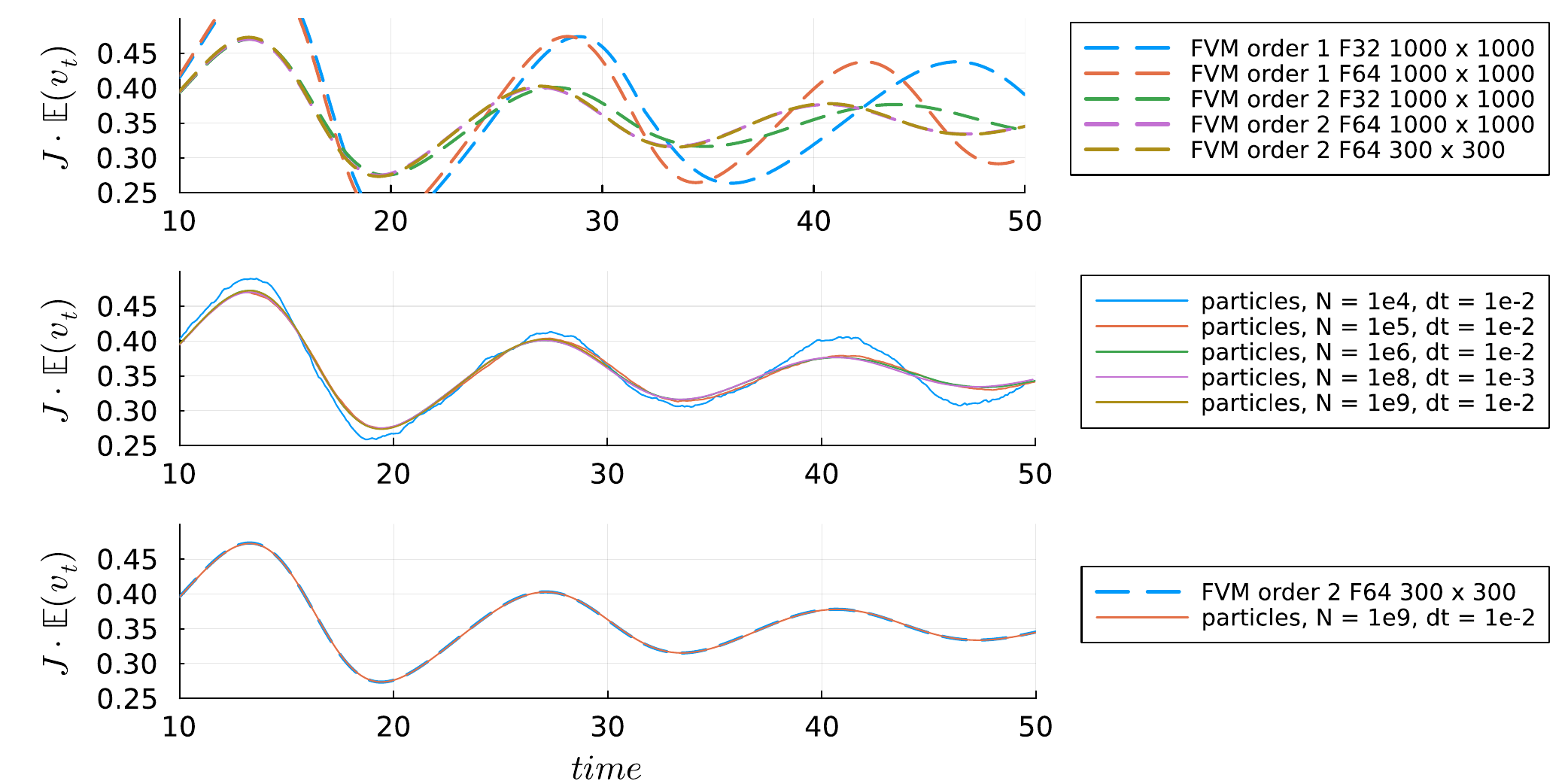}
	\caption{Plots of the recurrent current. Top: solutions of \eqref{eq:mf-elecMeMo} when varying the order of the numerical scheme, the precision of the arithmetic and the discretisation of $R$. Middle: solutions of the particle system \eqref{eq:nlFP} based on an Euler--Maruyama scheme when varying the number $N$ of neurons and the time step $dt$. Bottom: comparison of the solutions of \eqref{eq:nlFP} and \eqref{eq:elecMiMo} for parameter values for which the two curves are visually indistinguishable.
	$R = (-2.5,5)\times (0,10)$. Parameters
	$\sigma_v=0.33$ and $J = 0.93$.
	Other parameters as in figure~\ref{fig:electric-GH-DI}, see text.
	}		
	\label{fig:cmp1}
\end{figure}

As a first example, figure~\ref{fig:cmp1} compares the mean-field limit with the finite-size system. The figure consists of three rows.

The first row presents the time evolution of the solution of \eqref{eq:nlFP}, computed using first- and second-order numerical schemes, here finite volume methods abbreviated as FVM in the figure, single- and double-precision floating-point arithmetic (32-bit and 64-bit), and several discretisations of $R$.

\begin{remark}
	We perform some computations in single-precision floating-point arithmetic because our Apple GPU only supports this precision.
\end{remark}

The second row displays the corresponding time evolution for the system \eqref{eq:elecMiMo}, computed using an Euler--Maruyama scheme for different numbers $N$ of particles and different time steps $dt$.

\begin{remark}
In \cite{hutzenthaler_strong_2011}, Martin Hutzenthaler, Arnulf Jentzen and Peter Kloeden point out that, for a large class of SDEs with non-globally Lipschitz continuous coefficients such as \eqref{eq:elecMiMo},
Euler’s approximation converges neither in the strong mean-square sense nor in the numerically weak sense to the exact solution at any fixed finite time. However, this divergence is impossible to observe numerically, since it occurs with exponentially small probability as a function of the time step.
\end{remark}

The third row compares the solutions of \eqref{eq:nlFP} and \eqref{eq:elecMiMo} for parameter values for which the two curves are visually indistinguishable.
Note that the solution converges to the stationary state.

The main qualitative conclusion is that accurate computation of the nonlinear Fokker--Planck equation \eqref{eq:nlFP} requires both a second-order numerical scheme and double-precision floating-point arithmetic.

As for the number of particles required for good agreement between the mean-field limit and the solution of \eqref{eq:elecMiMo}, our experiments suggest that values of $N$ between $10^4$ and $10^5$ are sufficient, and such simulations are very fast. For comparison, we performed simulations of \eqref{eq:elecMiMo} with up to $10^9$ particles on a GPU (which is still quite fast).

\begin{figure}[!h]
	\centering
	\includegraphics[width=0.8	\textwidth]{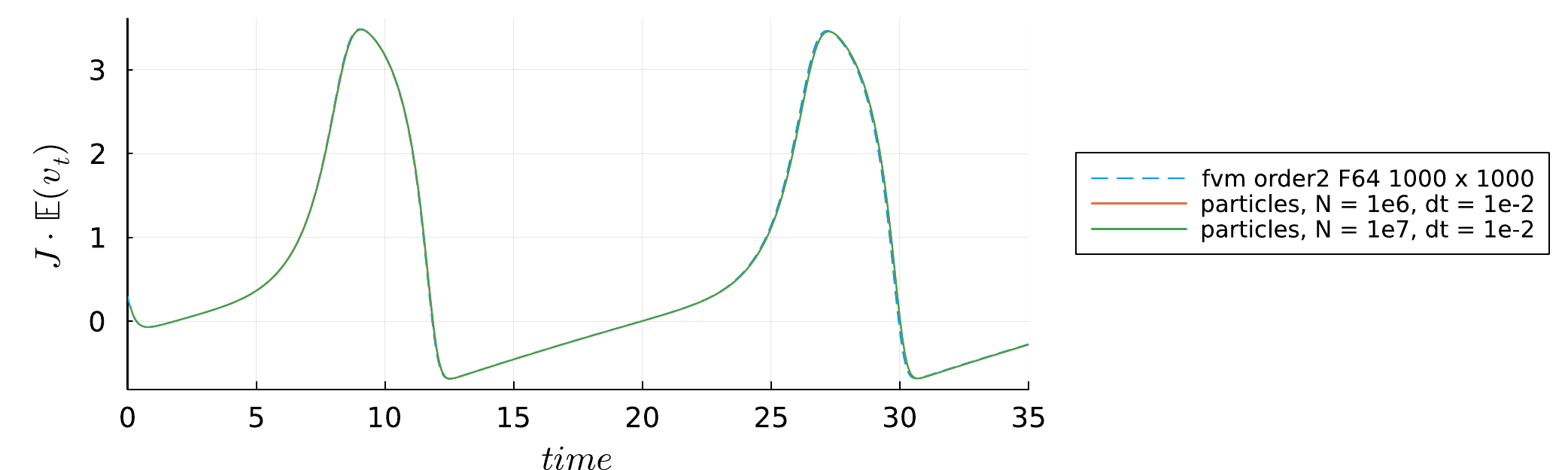}
	\includegraphics[width=0.99\textwidth]{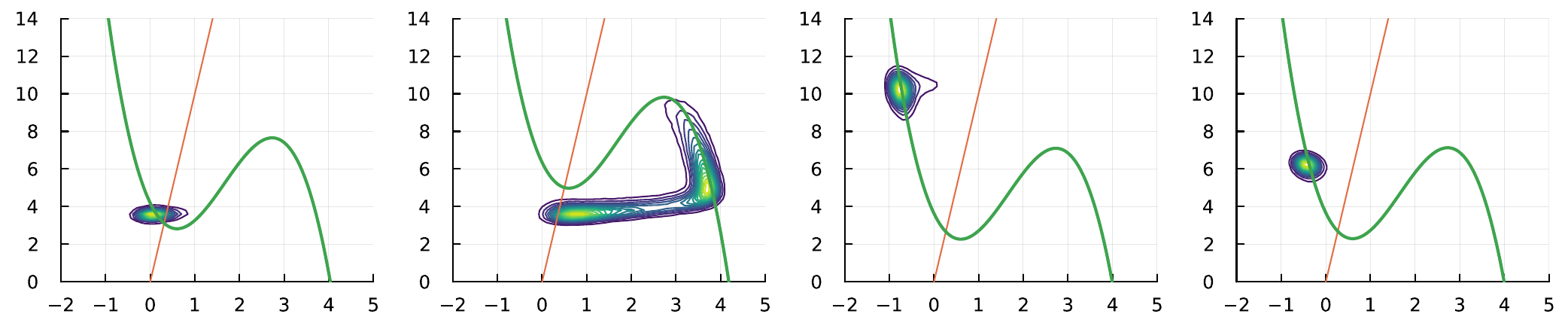}
	\caption{Top: plots of the recurrent current $J\mathbb{E}[v_t]$  corresponding to the solution of the nonlinear Fokker--Planck equation \eqref{eq:nlFP}, together with two solutions of the particle system \eqref{eq:elecMiMo} for $N=10^6$ and $N=10^7$ neurons. 
	Bottom: four snapshots of the time evolution of the periodic solution $p(t,v,w)$ to \eqref{eq:mf-elecMeMo}.
	Parameters: $\sigma_v=0.7$ and $J = 0.93$.
	Other parameters as in figure~\ref{fig:electric-GH-DI}.
	}		
	\label{fig:cmp2}
\end{figure}

We next consider the case of a periodic orbit, also referred to as a population spike. This provides a striking example of synchronisation in a finite-size population.

Figure~\ref{fig:cmp2} (top) shows the recurrent current $J\mathbb{E}[v_t]$ corresponding to the solution of \eqref{eq:mf-elecMeMo}, together with two solutions of the particle system \eqref{eq:nlFP} for $N=10^6$ and $N=10^7$ neurons. The three curves are nearly indistinguishable visually.
Figure~\ref{fig:cmp2} (bottom) displays four snapshots of the time evolution of the periodic solution $p(t,v,w)$ to \eqref{eq:mf-elecMeMo}. 

\subsection{Comparison with the bifurcation diagram obtained by direct numerical simulation}
\begin{figure}[!h]
	\centering
	\includegraphics[width=0.7\textwidth]{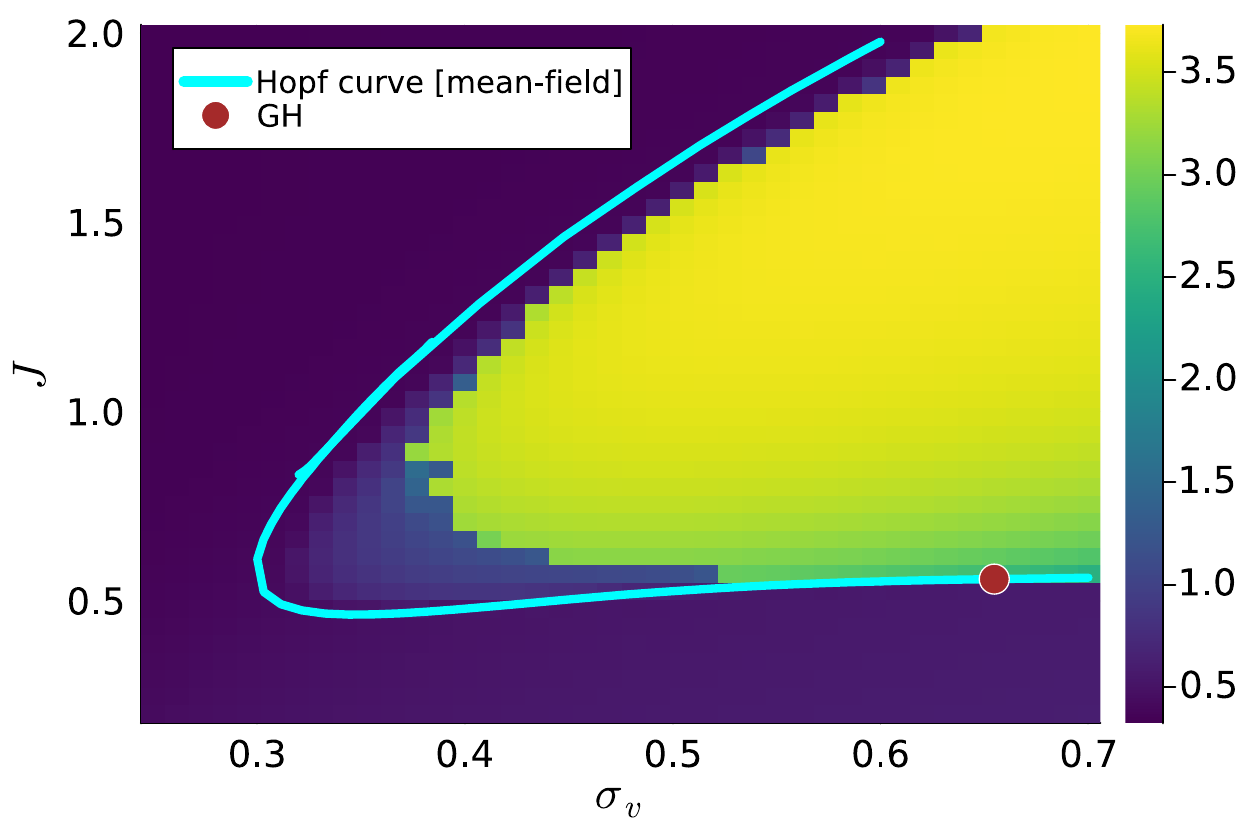}
	\caption{Maximum of oscillations obtained from simulations of the finite-size network ($N=10^6$). The Hopf bifurcation curve from figure~\ref{fig:electric-GH-DI} is overlaid for comparison. Parameters are identical to those used in figure~\ref{fig:electric-GH-DI}.}
	\label{fig:brute_force_1}
\end{figure}

In figure~\ref{fig:brute_force_1}, we compute a bifurcation diagram using a finite-size network ($N=10^6$) implemented on the GPU, for the same parameter set as in figure~\ref{fig:electric-GH-DI}. For each parameter pair $(\sigma_v, J)$, we simulate the network dynamics and record the time evolution, then plot the post-transient maximum of  \[I_{rec}^{(N)}(t)\equiv \frac JN\sum_{i=1}^Nv_i^{(N)}(t).\]

Depending on the parameters, the system settles either to a steady state (shown in dark blue) or to a periodic orbit. We overlay the Hopf bifurcation curve obtained in figure~\ref{fig:electric-GH-DI}, which indicates that oscillatory behaviour occurs inside the region enclosed by this curve. Near $\sigma_v \approx 0.3$, the oscillations have small amplitudes, consistent with those shown in figure~\ref{fig:periodic-orbit-elec}, while the “yellow” region corresponds to population spike-like dynamics.

While it might be tempting to conclude that such brute-force simulations are sufficient to construct numerical bifurcation diagrams, continuation methods are considerably more efficient and easier to interpret. Moreover, they provide additional dynamical information, such as the detection of higher-order bifurcations.

\appendix

\section{Maximal \texorpdfstring{$L^r$}{L\^r}-Regularity}
For convenience, we recall the definition of $\mathcal{MR}_r(\mathcal X)$ from \cite{pruss_moving_2016}, definition~3.5.1.
Let $J = \mathbb{R}_+$ or $(0,a)$ for some $a>0$ and let
$f \colon J \to X$. We consider the inhomogeneous initial
value problem
\begin{equation}\label{eq:ivp}
    \dot{u}(t) + \mL u(t) = f(t), \quad t \in J,
    \quad u(0) = u_0,
\end{equation}
in $L^r(J;\mathcal X)$ for $r \in (1,\infty)$.
The definition of \emph{maximal $L^r$-regularity}
for \eqref{eq:ivp} is as follows. We denote by $\mathcal X_\mL$ the domain $D(\mL)$ with the graph norm. 

\begin{definition}\label{def:max-reg}
Suppose $\mL \colon D(\mL) \subset X \to X$ is closed and
densely defined. Then $\mL$ is said to belong to the class
$\mathcal{MR}_r(J;\mathcal X)$ -- and we say that there is
{maximal $L_r$-regularity} for \eqref{eq:ivp} --
if for each $f \in L^r(J;\mathcal X)$ there exists a unique
\[
    u \in H_r^1(J;\mathcal X) \cap L^r(J;\mathcal X_\mL)
\]
satisfying \eqref{eq:ivp} a.e.\ in $J$, with $u_0=0$.
\end{definition}

We then define \[\mathcal{MR}_r(\mathcal X)\defe \mathcal{MR}_r(\mathbb R_+,\mathcal X).\]

\section{Proof of proposition~\ref{prop:EC}}\label{app:sde}
The coefficients are locally Lipschitz so that there is a unique solution given a random initial value $X_0$; it is defined on $[0, e)$ where $e\defe\inf\{t\ |\ \norm{X_t}=+\infty\}$. 
We introduce the increasing sequence $\tau_n = \inf \{ t \ge 0 : \norm{X_t} \ge n \}$ such that $e = \lim_{n \to \infty} \tau_n$. Let $t>0$; applying Itô's formula to $V(X_t)$ and using lemma~\ref{lem:lyapunovLhs}, one finds $\mathbb E(V(X_{t\wedge\tau_n}))\leq \mathbb E(V(X_0))+Kt$, for some positive constant $K$. From $V(X_{t \wedge \tau_n}) \ge V(X_{\tau_n}) \mathbf{1}_{\{\tau_n \le t\}}\geq n^2\mathbf{1}_{\{\tau_n \le t\}}$, it follows that
\[
\mathbb P(\tau_n\leq t)\leq \frac{\mathbb E(V(X_0))+Kt}{n^2},
\]
whence $\lim_{n \to \infty} \mathbb P(\tau_n\leq t) = 0$; hence we obtain $\mathbb P(e\leq t)=\mathbb P(\cap_n\{\tau_n\leq t\})=\lim_{n \to \infty}\mathbb P(\tau_n\leq t)=0$ for all $t > 0$. Therefore $\mathbb P(e=\infty)=1$.
\rem{$\mathbb{P}(\tau_e < +\infty) = \mathbb{P}\left( \bigcup_{k=1}^{\infty} \{\tau_e \le k\} \right) \le \sum_{k=1}^{\infty} \mathbb{P}(\tau_e \le k) = 0$}

\bibliographystyle{alphaurl}
\bibliography{article-arxiv.bib} 

\end{document}